# Digital Transformation of Blockchain Technology Through Design Science Research in Information Systems[*]

**Rafsun Sheikh and Shah J Miah**

Newcastle Business School, The University of Newcastle, NSW, Australia
Email(s): mdrafsun.sheikh@uon.edu.au; shah.miah@newcastle.edu.au

## Abstract

**Purpose:** Blockchain Technology (BT) is rapidly disrupting Information Systems (IS), yet the full scope of this digital transformation remains fragmented across the literature. Traditional manual reviews struggle to capture the breadth of this spread. This study aims to reveal the semantic landscape of BT-oriented Design Science Research (DSR) and identify the key drivers, value propositions, and barriers influencing modern IS design.

**Design/methodology/approach:** To generate new knowledge on BT artifacts, this study analyzes 348 existing studies using a proposed Natural Language Processing (NLP) framework named *"IntelliAnA"* (Intelligent Analyzer). Moving beyond manual coding, the study utilizes Latent Dirichlet Allocation (LDA) topic modeling to statistically uncover hidden thematic structures and diffusion patterns of BT within the DSR corpus.

**Findings:** The analysis reveals that sustainability, trust, and transparency are the primary drivers fueling the digital transformation of IS via BT. The study identifies critical impact areas, specifically supply chain, finance, and healthcare, where BT offers enhanced value through decentralization. However, the transition is obstructed by significant technical scalability issues, organisational resistance, and regulatory ambiguity.

**Originality:** This paper contributes to the field by introducing an AI-driven methodological approach (*IntelliAnA*) to the literature review process itself. It offers a complete data-driven roadmap of the conjunction between DSR and BT and distinguishes between hype and the reality of practical IS implementation.

[*] *Preprint. This is the version of the paper submitted to the Journal of Innovative Digital Transformation (Emerald Publishing) on 13 December 2025, before peer review. It contains no changes made in response to peer review. The paper was accepted for publication on 30 January 2026. The published version will differ from this preprint; please cite the published version when it becomes available.*

# 1. Introduction

Blockchain technology (BT)-based information systems (IS) applications have been widely explored over the past few years, marking a significant shift in the digital transformation of e-commerce. This spread is driven by the unique nature of BT, which enables peer-to-peer (P2P) distributed data systems, decentralised data governance, self-executing immutable digital contracts known as smart contracts, and transparent digital asset management (Viriyasitavat & Hoonsopon, 2019). BT-oriented IS employs algorithms that allow the processing and settling of global transactions in real-time without third-party verification, fundamentally restructuring the architecture of modern digital payment solutions.

While many studies have explored the impact of BT across various areas of IS design, very few have examined the technology's potential from a design perspective. It is highly inefficient to design and develop a complex BT-based artifact to solve a particular problem without understanding the design methodologies explored in previously conducted studies. Design Science Research (DSR) (Hevner et al., 2004) guidelines are a rapidly adopted methodology in the scientific community for designing, developing, and evaluating problem-solving artifacts. Several BT artifacts have been designed within IS using DSR (Lautenschlager et al., 2025; Basheer et al., 2023; Azevedo et al., 2023). Conducting a theoretical analysis of the current status of BT research following DSR methodology is essential to offer a new landscape of knowledge that helps researchers recognise disruptive influences, distinguish between hype and reality, and guide future DSR agendas.

To address the limitations of manual reviews in keeping pace with the exponential growth of published literature, this study proposes a digital transformation of the review process itself. The study developed a Natural Language Processing (NLP) based approach, referred to as the Intelligent Analyser (*IntelliAnA*), to systematically analyse and synthesise relevant research. Unlike traditional reviews, this approach utilises Artificial Intelligence (AI)-based semantic analysis to uncover latent patterns in the text. The study seeks to answer specific research questions to pinpoint relevant findings:

*RQ: What blockchain-oriented artifacts follow DSR guidelines, and how do they influence future research practices in IS?*

The study further defines the following research objectives (ROs):

*RO1: Identify key drivers behind BT-oriented applications and DSR methods.*
*RO2: Determine the areas where BT can add value to IS research.*
*RO3: Analyse organisational and user challenges to BT application design.*
*RO4: Outline key components for a future research agenda focused on BT in IS.*

This study begins with an overview of the architectures of BT and DSR, then discusses the methodology employed. From the research databases, the study identifies key approaches to blockchain in existing academic IS literature. Next, the study reviews insights from the literature regarding the ROs. The study concludes by emphasising its contribution to the field and addressing its limitations.

# 2. Study Background

## 2.1 Blockchain technology

BT offers a distributed data infrastructure that securely records data using a cryptographic hash function (Miah et al., 2021). This technology comprises data records called blocks. When a transaction occurs, it is recorded in a block, which is then linked to the previous and subsequent blocks. Transactions can include tangible, intangible, or digital assets and currencies transferred from one party to another (Christidis & Devetsikiotis, 2016). These blocks form an unbreakable chain, earning the name "blockchain". Blocks are verified by nodes on a BT network that follow a standard protocol known as the consensus mechanism, and each node stores a copy of the blockchain. The consensus mechanism is also used to verify transactions, ensuring the chain remains immutable (Bashir, 2017). Once assembled, the blocks cannot be altered or erased, as the consensus mechanism oversees transaction verification and network management (Cheng et al., 2017) (Figure 1). Therefore, BT is a giant, immutable, and transparent spreadsheet suitable for registering multiple asset types and for an accounting system to transact those assets globally.

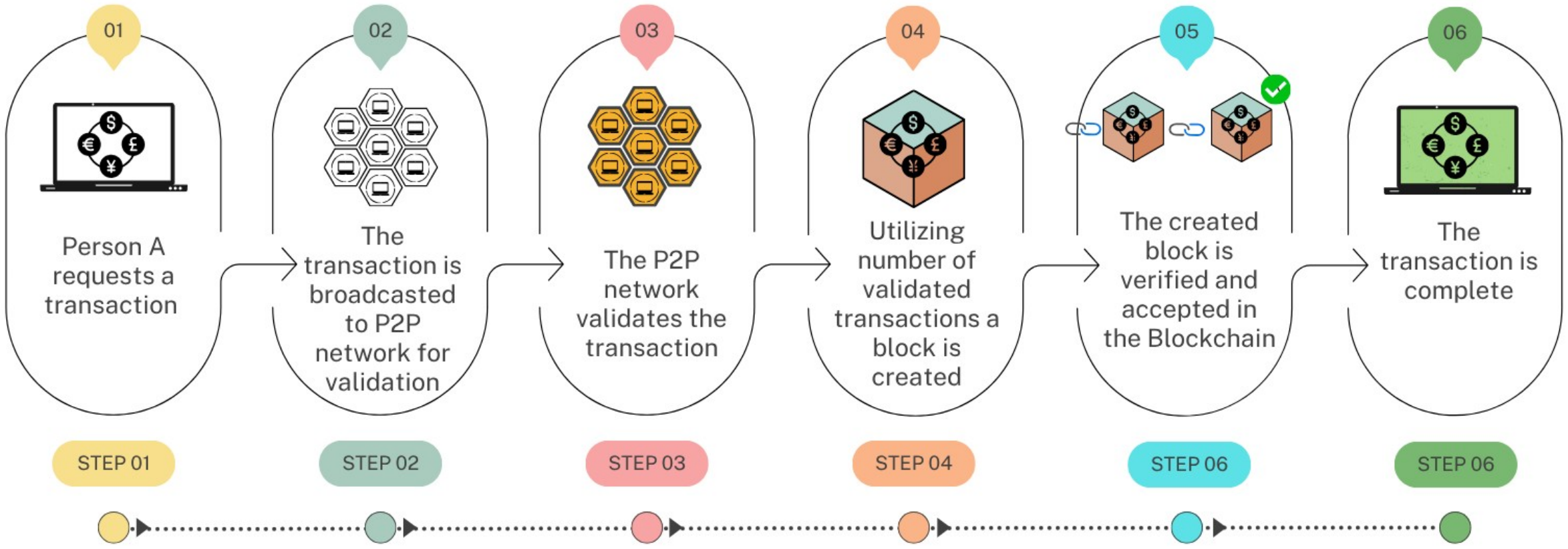

Figure 1: Blockchain working procedure

In BT-based IS solutions, no single party controls the network or the data. The entire data infrastructure is transparent to all participants through a Peer-to-peer (P2P) network. Each node can directly verify a transaction's records without an intermediary. Modern encryption and verification methods effectively secure blockchain data from unauthorised access or tampering. Since blocks cannot be overwritten, users can access a complete audit trail of activities (Sheikh et al., 2025). Decentralised storage minimises the risk of a single point of failure, a common problem in centralised databases (Weerawarna et al., 2023).

## 2.2 Literature Review in BT Research

Several literature reviews have examined the adoption of BT across various IS domains. Literature analysis can offer not only future research directions but also enhance design knowledge for researchers and practitioners. For example, a content analysis of 52 healthcare analytics studies found that, despite its clear advantages, few of them used design science to develop their solutions (Miah, Gammack, et al., 2020). However, there has been a lack of such analysis of BT design applications in IS domains. Most academic literature review articles published either focus on domain-specific problems or specific technological interventions. Table 1 illustrates some key literature review studies. This study aims not only to offer a broader view of current trends in BT-oriented application research but also to expand upon previous reviews by developing an appropriate intelligent analysis framework that promotes the utilisation of modernised design methodologies within IS research.

*Table 1. Details of some BT-based literature review studies*

| Existing studies | Literature review methodologies | Aims of the analysis |
| --- | --- | --- |
| Sharma et al. (2025) | ISM-DEMATEL modeling | Identify enablers for BT adoption in agricultural supply chains and propose a 12Rs framework. |
| Kayikci & Khoshgoftaar (2024) | 14 Articles, Literature review | Explores integration of BT and machine learning across several industries (finance, medicine, supply chain, security). |
| Sahoo et al. (2024) | 146 articles, bibliometric analysis | Provide a technological overview of blockchain for sustainable supply chain management. |
| Nowrozy et al. (2024) | 130 studies, Systematic survey | Clarify the definitions of privacy, confidentiality, and security (PCS) in Electronic Health Records (EHR) systems, and propose fusion strategies to enhance PCS in EHR systems. |
| Sisi & Souri (2024) | 37 studies, Systematic literature review | Classify blockchain-based green energy strategies in mobile crowd sensing and blockchain deployment models. |
| Mulligan et al. (2024) | 1,403 studies, systematic literature review | Assess the blockchain’s role in sustainability and policy impact by reviewing regulatory frameworks such as ESG, SDGs, and COP27. |
| Kayikci et al. (2024) | 50 articles, SLR + QCA + Fuzzy-DEMATEL | Explore blockchain entrepreneurship roles in the transition to a circular supply chain. |
| Gupta et al. (2024) | 152 studies, literature review + expert inputs + DEMATEL & GTMA | Identify and prioritise barriers to blockchain adoption for carbon-neutral logistics. |
| Surucu-Balci et al. (2024) | 59 articles, thematic analysis | Examine blockchain and cloud-based digital information sharing in maritime supply chains. |
| Saif & Islam (2024) | 25 articles, thematic analysis | Develop theoretical themes for Employee-Systems Interaction and a blockchain framework for human resource management. |

## 2.3 Design Science Research

DSR focuses on creating, implementing, evaluating, and adapting artifacts for problem-solving, emphasising the design of solution artifacts valuable for BT model development in IS domains. It is a popular approach for designing IS solutions (Gregor & Hevner, 2013; Hevner & Chatterjee, 2010). DSR improves upon traditional methods and aims to develop ideas, practices, technical skills, and items that enhance the examination, design, implementation, use, and management of IS frameworks (Gregor & Hevner, 2013). Design science is a result-oriented research paradigm that aims to produce innovative IS artifacts (Spasic & Nenadic, 2020). Its reach also extends beyond technology products; a design-based research approach, for instance, was used to conceptualise and evaluate a new business data science degree programme (Miah, Solomonides, et al., 2020). DSR seeks to enhance the functionality of artifacts through development and performance evaluation (Peffers et al., 2007). These artifacts can range from software applications, rigorous statistical models, and equations to narratives and natural language descriptions (Wieringa, 2014). Recent DSR studies illustrate this range, including a graph-based knowledge discovery model that structures findings extracted from scholarly articles on dementia (Fahd et al., 2022) and a conceptual mobile-based learning management system designed for correctional officers (Sabharwal et al., 2023). BT applications involve adaptable software, hardware, and human interfaces, presenting unique and challenging design problems that necessitate a resilient methodological approach, thus making DSR especially relevant.

DSR is based on the framework outlined by Hevner et al. (2004), which adheres to seven guidelines across three main project phases: identifying business problems and artifact types; creating and evaluating artifacts; and ultimately contributing to research and communicating results. These guidelines offer valuable criteria for defining an IS research problem space, specifying a design-based artifact solution, implementing it, assessing effectiveness, and sharing study details and outcomes. DSR aims to create a viable artifact and can be categorised into five types: construct, model, method, instantiation, or design theory (Hevner et al., 2004). The goal is to develop technology-driven solutions for significant and relevant business problems. The utility, quality, and effectiveness of a design artifact must be thoroughly demonstrated through well-designed evaluation methods. Successful design-science research provides transparent and verifiable contributions across the design artifact, its foundational principles, and associated methodologies. It relies on applying rigorous methods to construct and assess the artifact, seeking to use available resources to achieve desired outcomes while respecting the laws within the problem environment. Additionally, the presentation of research findings must be clear and compelling for both technology-focused and management audiences.

# 3. Research Methodology

Following the PRISMA protocol (Page et al., 2021), *IntelliAnA* offers a meticulous method for building a reliable knowledge base. The main goal of this method is to analyse how BT is adopted and integrated from an organisational perspective within the IS fields. Specifically, the study aims to identify the different phases, methodologies, and BT features, and to trace the evolution of BT application areas. The proposed *IntelliAnA* integrates an NLP technique, topic modeling using LDA (Latent Dirichlet Allocation) (Blei et al., 2003), in an iterative process. Figure 2 shows an overview of the *IntelliAnA* framework. In IS design research, Hevner et al. (2004) outlined seven guidelines for implementing DSR: (1) designing artifacts, (2) identifying problems, (3) evaluating solutions, (4) contributing to research, (5) ensuring research rigor, (6) designing a search process, and (7) sharing results. The methodology for developing the LDA topic analysis artifact aligns with these seven DSR guidelines.

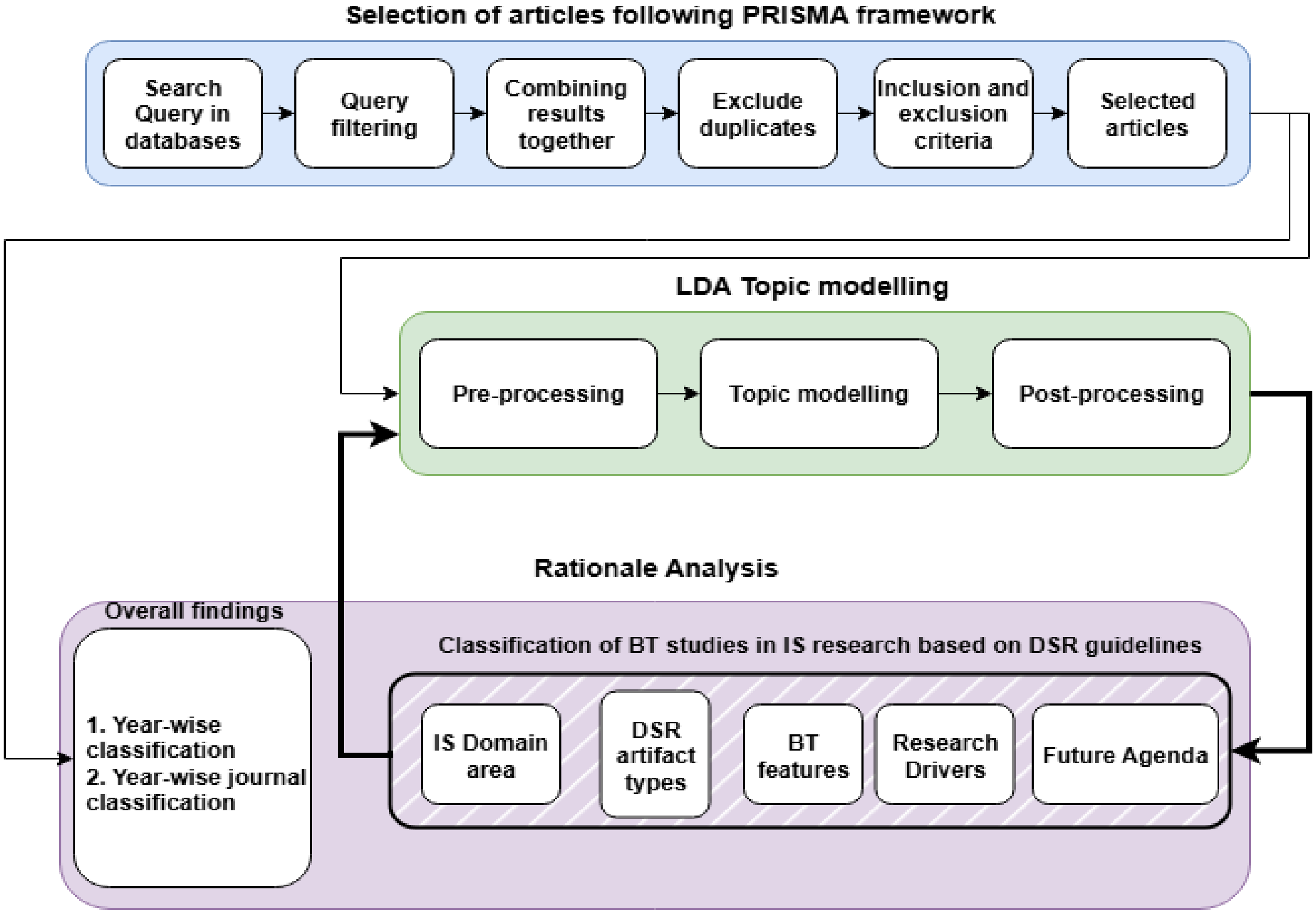

Figure 2: Proposed *intelliAnA* framework

## 3.1 IntelliAnA

The *intelliAnA* combines traditional review methods with topic modeling (Kushwaha et al., 2021), a probabilistic text-mining technique in computer science used in many studies (Sabharwal & Miah, 2022; Sabharwal et al., 2025). More broadly, pattern-mining approaches have been used to uncover hidden structures in large datasets in other domains, for example to identify tourists' preferred destinations (Islam et al., 2021). The study designed an LDA-based framework (DiMaggio et al., 2013; Koltsova & Koltcov, 2013) for broad adoption. LDA is an unsupervised, probabilistic ML algorithm that identifies topics by analysing word co-occurrence patterns, with each topic represented as a probability distribution across documents.

Initially, documents must be transformed into a machine-readable format, emphasising only their key features for effective topic modeling. This process comprises three stages: pre-processing, topic modeling, and post-processing, as shown in Figure 3. To support future researchers, the study has made the code available on GitHub repository with default settings (https://github.com/rafsunsheikh/BT_in_IS_research_rationale_analysis).

### 3.1.1 Pre-processing

The study follows a seven-step pre-processing process, which is detailed below in Figure 3 as part B:

(1) Load data: Import the text data file using a Python command.
(2) Optical character recognition (OCR): Recognise characters with OCR from PDF files and convert them into text.
(3) Filter non-English words: Remove words not in English.
(4) Document tokenisation: Split the text into sentences, then split sentences into words. Convert all words to lowercase and remove punctuation.
(5) Text cleaning: Clean the text
(6) Word lemmatisation: Change third-person words to first person and convert past and future verbs to the present tense.
(7) Remove stop words: Eliminate all stop words.

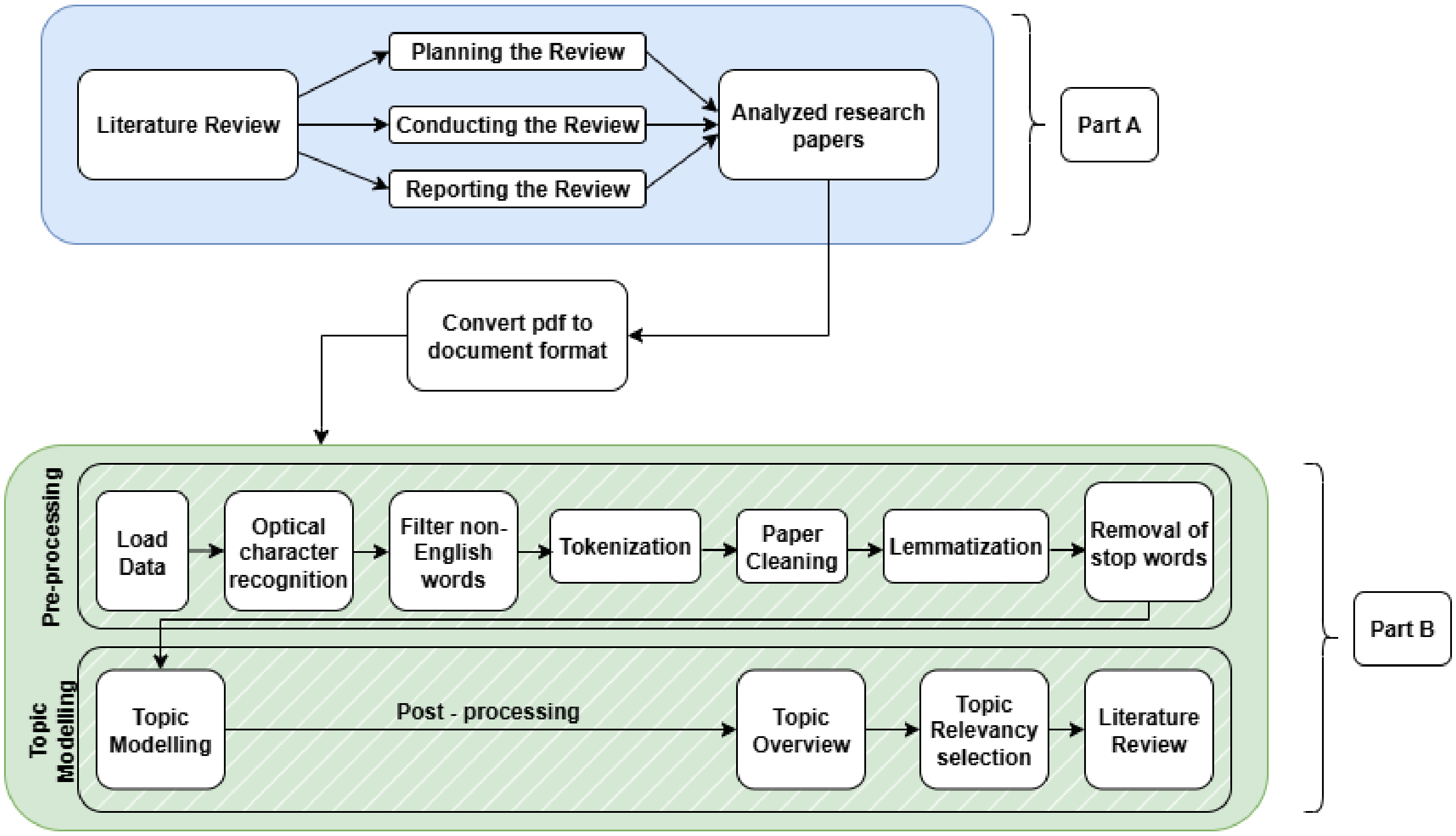

Figure 3: Proposed LDA framework (Base framework adopted from Sabharwal & Miah (2022))

### 3.1.2 Semantic Landscape Analysis using LDA

To address the research objectives, this study moves beyond manual content analysis to perform a semantic landscape analysis. As illustrated in Figure 3 B, all selected research articles were used for LDA topic modeling. LDA represents documents as mixtures of topics, where a topic is a probability distribution over words. As detailed in the framework (Figure 3), the study utilises two matrices:

(1) $\Theta_{td} = P(t|d)$: The probability of the topic $t$ given document $d$.
(2) $\Phi_{wt} = P(w|t)$: The probability of a word $w$ given topic $t$.

The probability of a word given a document, $P(w|d)$, is equal to:

$$P(w|d) = \sum_{t \in T} P(w|t, d) P(t|d)$$

Assuming conditional independence, $P(w|t,d) = P(w|t)$, the equation simplifies to:

$$P(w|d) = \sum_{t=1}^{T} p(w|t) p(t|d)$$

That is the dot product of $\Theta_{td}$ and $\Phi_{wt}$ that enables the mathematical determination of the dominant themes (drivers, barriers, and application areas) embedded in the selected articles, without the bias of subjective manual filtering.

### 3.1.3 Post-processing

The post-processing phase focuses on identifying and labeling relevant topics for the literature review. The LDA model generates a list of topics with probability scores for each publication. The algorithm assigns each publication to a topic and ranks them based on the highest probability for each pair. To reduce errors in topic identification, the most common words in each topic are examined, followed by a review of the publications. After this review, the issues are compiled into a ranked list.

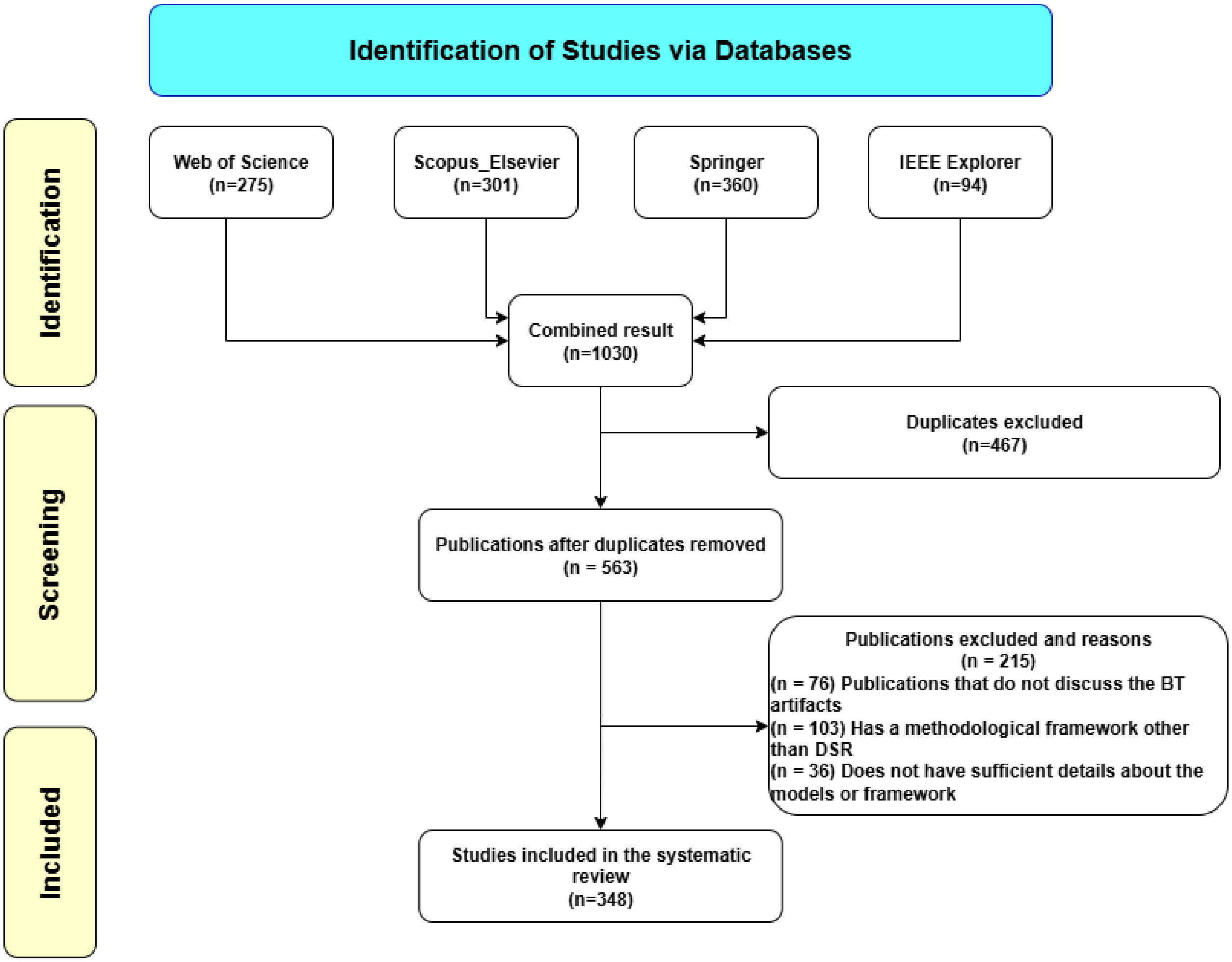

Figure 4: Selection of articles based on PRISMA guidelines

Following the database search to identify publications, they were selected using specific inclusion and exclusion criteria. These criteria were continually developed and refined in response to the study's evolving focus and goals. Various factors were considered to narrow the scope, expand the study’s perspective, and include only pertinent publications. Titles, keywords, abstracts and the primary texts of articles were studied to determine their suitability for inclusion. Articles that specified aspects of the blockchain and followed the DSR methodology to develop BT artifacts in IS domains, philosophy, or practices received further scrutiny (Bryman, 2016). Moreover, to identify DSR, guided BT studies that addressed the purposes of blockchain use were selected (Bryman, 2016). All these criteria are elaborated in Table 2.

*Table 2: Inclusion and exclusion criteria*

| Inclusion Criteria | Exclusion Criteria |
| --- | --- |
| Publications that discuss the BT artifacts in IS research | Publications that do not discuss the BT artifacts |
| Has a DSR methodological framework | Has a methodological framework other than DSR |
| Published in the English language | Not published in English |
| Application-oriented literatures have sufficient details about the model or framework | Application-oriented literature does not have sufficient details about the models or framework |

## 3.3 Search Strategy and Data Extraction

The study employed a bottom-up approach to gather sample articles. The study conducted an independent search using keywords across various databases, including Web of Science, Elsevier Scopus, Springer Nature, and IEEE Xplorer. The study filtered results from 2016 through July 29, 2025, to focus on the past 10 years. Only peer-reviewed scholarly articles were included to ensure academic rigor and quality (Tranfield et al., 2003). Table 3 displays the search terms used across the databases for the literature search.

*Table 3: Search strings used in database search*

| Database | Search Query | Number of Retrieved articles |
| --- | --- | --- |
| Web of Science | ("blockchain" OR "block chain" OR "digital ledger", "distributed ledger" OR "shared ledger") AND ("DSR" OR "design science" OR "design science research" OR "design research")(topic) | 309 |
| | Publication Years: 2025 or 2024 or 2023 or 2022 or 2021 or 2020 or 2019 or 2018 or 2017 or 2016 | 284 |
| | Document Types: Article or Review Article or Proceeding Paper | 275 |
| | Languages: English | 275 |
| Scopus | TITLE-ABS-KEY ( ("blockchain" OR "block chain" OR "digital ledger", "distributed ledger" OR "shared ledger") AND ("DSR" OR "design science" OR "design science research" OR "design research") ) | 311 |
| | AND(EXCLUDE ( DOCTYPE,"ch" )) | 302 |
| | AND PUBYEAR > 2015 AND PUBYEAR < 2026 | 302 |
| | AND (LIMIT-TO (LANGUAGE, “English”)) | 301 |
| Springer Nature | ("blockchain" OR "block chain" OR "digital ledger", "distributed ledger" OR "shared ledger") AND ("DSR" OR "design science" OR "design science research" OR "design research") | 480 |
| | Content Type: Article or Research Article or Conference paper or Review article | 375 |
| | Start Year: 2016 and End Year: 2025 | 371 |
| | Languages: English | 360 |
| IEEE Explorer | ("blockchain" OR "block chain" OR "digital ledger", "distributed ledger" OR "shared ledger") AND ("DSR" OR "design science" OR "design science research" OR "design research") | 96 |
| | Year: 2016 - 2025 | 95 |
| | Publication Type: Conferences or Journals | 94 |

# 4. Findings

A total of 348 selected studies were analysed to identify BT artifact design in IS research using *intelliAnA* (Figure 4). The study highlighted the top topics, their key keywords, and showed the distribution with graph visualisations. Additionally, the study creates figures for BT studies categorised by IS domains and DSR artifact types.

## 4.1 Topic Modelling Results

The implications of LDA have yielded some interesting topic areas from the collection of publications. LDA topic model primarily depends on *‘id2word’* dictionary and the *‘corpus—doc_term_matrix’* parameter. The model identified 50 topics, by a set of 10 keywords, with each keyword holding a specific weight within its topic. These topics, such as Topic 0, are examined and interpreted within the LDA framework.

*(0, '0.021*"blockchain" + 0.012*"chain" + 0.010*"framework" + 0.010*"technology" + 0.009*"design" + 0.008*"system" + 0.008*"supply" + 0.008*"management" + 0.008*"smart" + 0.008*"science" + 0.007*"systems" + 0.006*"study" + 0.006*"information" + 0.005*"approach" + 0.005*"trust" + 0.005*"construction" + 0.005*"healthcare" + 0.005*"iot" + 0.004*"security" + 0.004*"digital"')*

The study’s method for determining the optimal number of topics involves building LDA models with a range of ‘K’ values using the topic coherence score and typically selecting the ‘K’ at which topic coherence growth slows, yielding meaningful, interpretable topics. However, choosing a much higher 'K' can lead to granular subtopics but may cause keywords to repeat across multiple topics, reducing clarity. Figure 5 illustrates the coherence value graph up to 50 topics. The highest coherence score of 0.3126 was found for LDA with 49 topics; the second-highest value is 0.3107 for 39 topics, and the next-highest coherence score is 0.3098 for 22 topics.

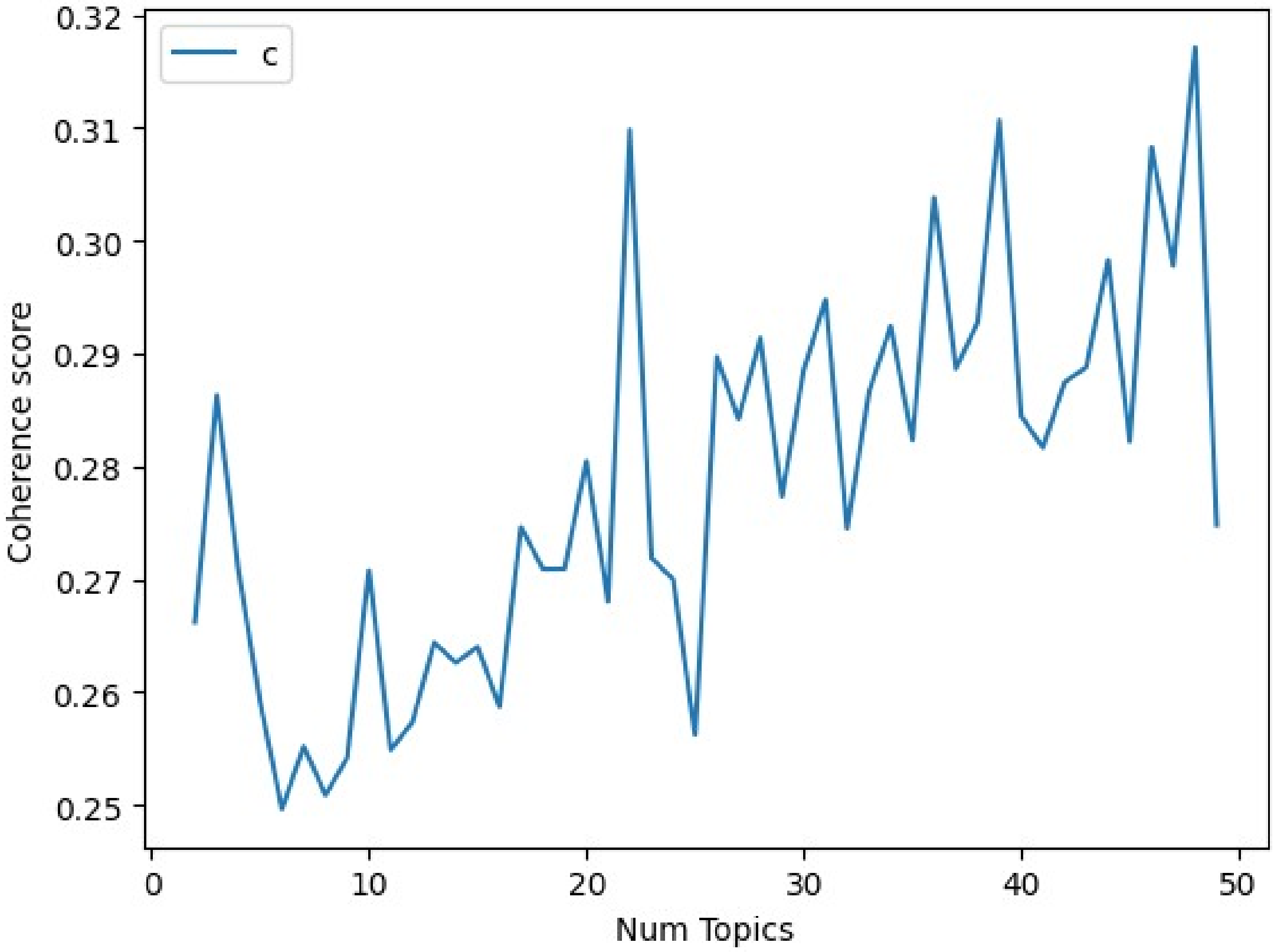

Figure 5: Coherence scores for a variable number of topics

Initial 50-topic model shown in Figure 6, had a topic coherence value of *0.312662919921836* and a log-perplexity of *-7.632651825774241*. A higher coherence score and a lower perplexity indicate a better model for measuring LDA's efficiency. Topics and associated keywords were analysed using an interactive chart with the pyLDAvis libary. This visualisation shows significant overlap among these topics, resulting in many small, clustered bubbles. This suggests that several keywords were repeated across the 50 topics. To address the issue, the study identified the optimal number of topics as 22. The corresponding pyLDAvis visualisation in Figure 7 demonstrated a superior topic structure, where larger, more distinct bubbles were well-distributed. This ensured that each topic had a prominent, semantically unique interpretation with minimal keyword overlap.

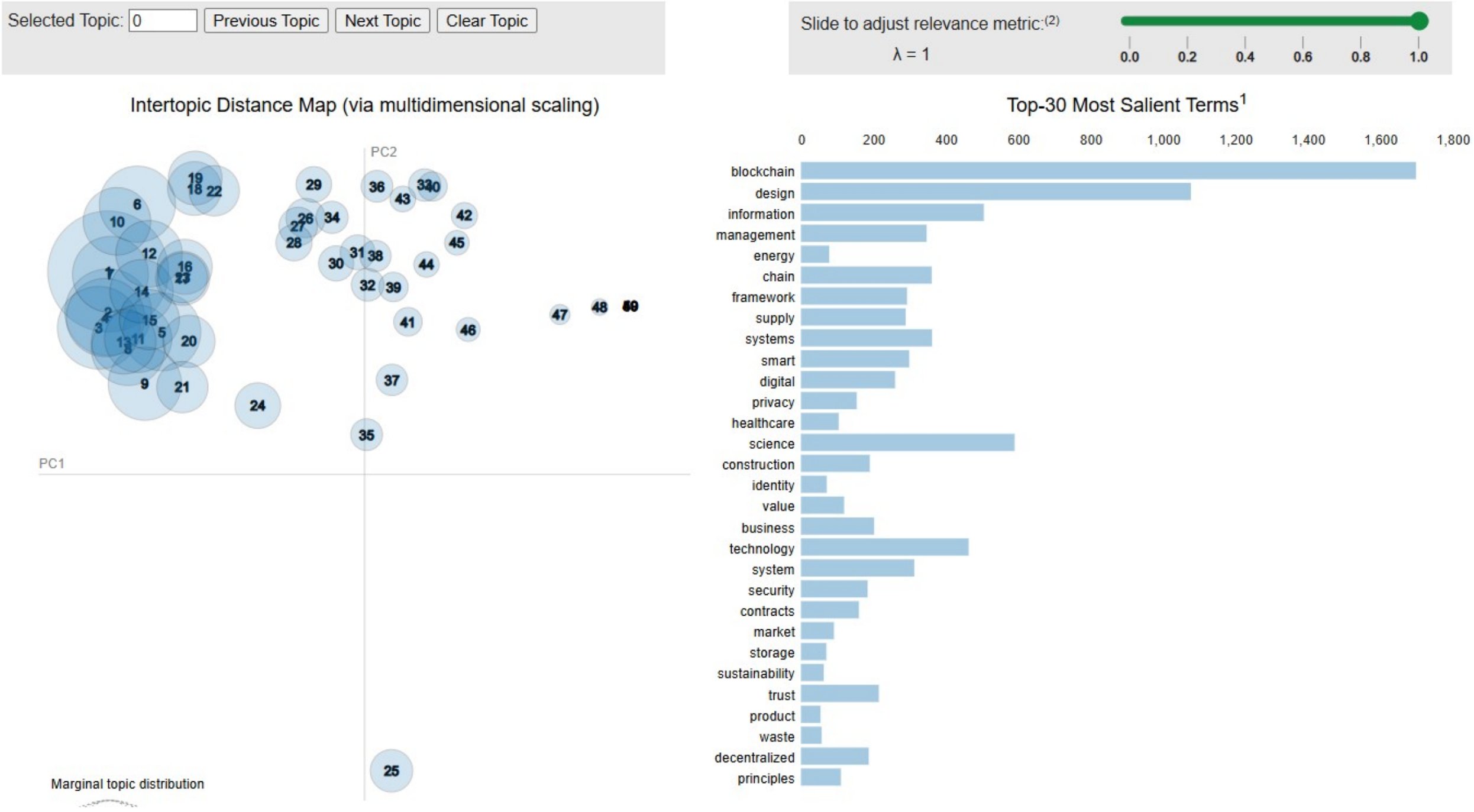

Figure 6: PyLDAvis visualisation with 50 topics of DSR-guided BT application in IS research

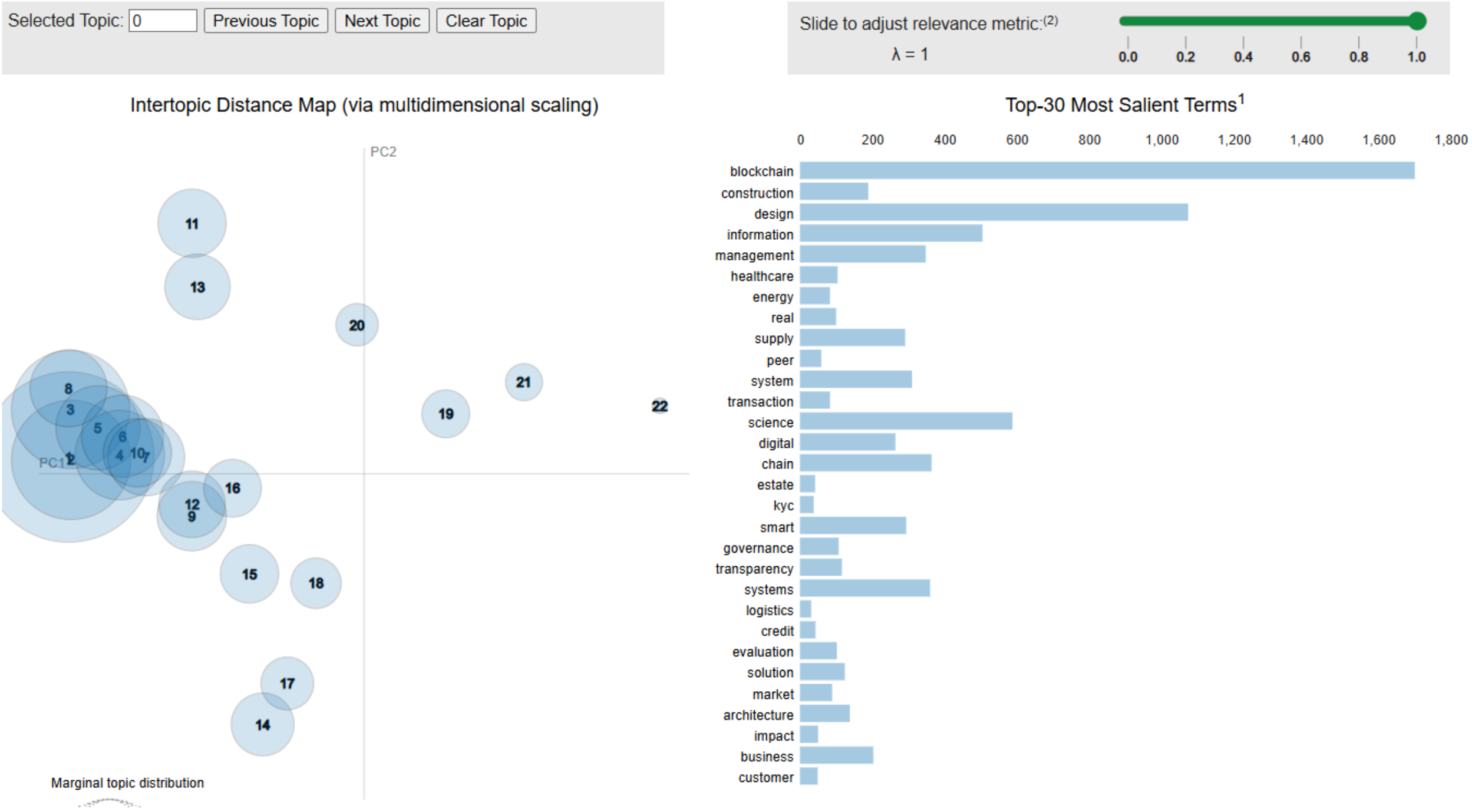

Figure 7: PyLDAvis visualisation with 22 vital topics of DSR-guided BT application in IS research

Larger bubbles indicate greater prevalence. As illustrated in Figure 8, topic 1 covers design science following BT artifact design in IS domains such as supply chain management, construction, IoT, smart systems, governance and prototype development. A detailed analysis of the topics, implemented in Jupyter Notebook, is available in the GitHub Repository (https://github.com/rafsunsheikh/BT_in_IS_research_rationale_analysis).

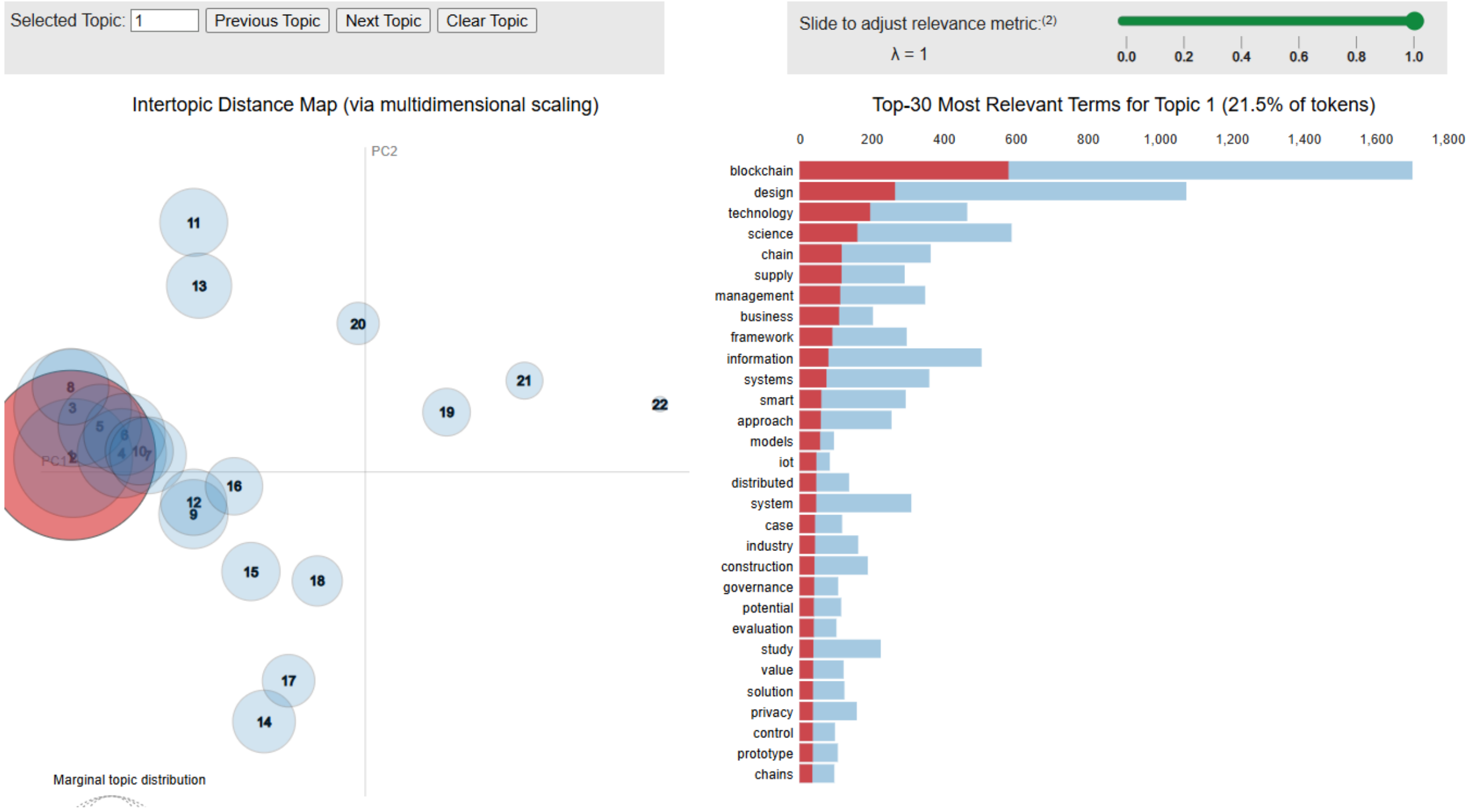

Figure 8: PyLDAvis visualisation with topic 1

In Figure 8, red bars indicate the frequency of a specific topic for a particular term. The word ’blockchain' appears approximately 1800 times overall, with 600 occurrences within topic 1. The word with the longest red bar is the most frequently used among the keywords associated with that topic. The practical use of topic modelling is to identify the main topic in each document. The study determined the topic with the highest percentage contribution in each document, as demonstrated in Figure 9.

| | Document_No | Dominant_Topic | Topic_Perc_Contrib | Keywords | Text |
|---|---|---|---|---|---|
| **0** | 0 | 19 | 0.5374 | blockchain, design, technology, science, chain... | [overcoming, transparency, trade, designing, b... |
| **1** | 1 | 3 | 0.7906 | blockchain, design, science, case, information... | [blockchain, digital, rights, management, syst... |
| **2** | 2 | 5 | 0.5399 | blockchain, information, design, systems, fram... | [blockchain, digital, product, passport, desig... |
| **3** | 3 | 2 | 0.994 | design, blockchain, trust, supply, chain, digi... | [toward, seamless, mobility, service, providin... |
| **4** | 4 | 4 | 0.9945 | design, systems, blockchain, science, informat... | [scefsta, smart, contract, enabled, fair, secu... |
| **5** | 5 | 19 | 0.8926 | blockchain, design, technology, science, chain... | [hybrid, smart, iot, detection, prevention, fr... |
| **6** | 6 | 2 | 0.5392 | design, blockchain, trust, supply, chain, digi... | [novel, framework, identify, cybersecurity, ch... |
| **7** | 7 | 19 | 0.9917 | blockchain, design, technology, science, chain... | [designing, governance, blockchain, traceabili... |
| **8** | 8 | 17 | 0.8778 | blockchain, design, science, architecture, tec... | [budgetary, control, adoption, consortium, blo... |
| **9** | 9 | 10 | 0.9954 | blockchain, design, credit, evaluation, financ... | [formalizing, simulating, token, aspects, bloc... |
| **10** | 10 | 19 | 0.6778 | blockchain, design, technology, science, chain... | [framework, blockchain, enabled, supply, chain... |
| **11** | 11 | 19 | 0.9933 | blockchain, design, technology, science, chain... | [monitoring, value, chains, organic, beverages... |
| **12** | 12 | 2 | 0.739 | design, blockchain, trust, supply, chain, digi... | [blockchain, enabled, traceability, certificat... |
| **13** | 13 | 13 | 0.7528 | construction, management, blockchain, system, ... | [fungible, tokens, operations, supply, chain, ... |
| **14** | 14 | 19 | 0.9944 | blockchain, design, technology, science, chain... | [blockchain, enabled, construction, demolition... |
| **15** | 15 | 21 | 0.9943 | blockchain, energy, design, science, framework... | [blockchain, deployment, framework, protecting... |
| **16** | 16 | 10 | 0.9942 | blockchain, design, credit, evaluation, financ... | [blockchain, technology, securing, present, er... |
| **17** | 17 | 18 | 0.9946 | energy, design, blockchain, chain, market, sys... | [implementation, block, chain, technology, eur... |
| **18** | 18 | 13 | 0.8063 | construction, management, blockchain, system, ... | [monitoring, controlling, engineering, project... |
| **19** | 19 | 9 | 0.9938 | blockchain, chain, supply, design, smart, appr... | [inter, organisational, collaboration, blockch... |

Figure 9: Dominant topics with topic percentage contributions

The post-processing step was to analyse the findings and create a clear interpretation of the topics in each document. This involves evaluating the most frequently used words that distinguish each topic. The most common words for literature in topic 2 are "blockchain" and "financial system" indicating that BT design in the financial sector is a key focus. Each topic is numbered from 0 to 21, with the corresponding keywords displayed in Table 4. The study provides an overview of the main areas explored within the 348-study corpus, categorized into 22 topics.

*Table 4: Topic words for the top 22 topics*

| Topic Number | Topic Words |
|---|---|
| 0 | blockchain, design, science, governance, payment, fractional, smart, accounting, circular, study |
| 1 | blockchain, design, science, financial, accounting, system, reporting, big, insurance, healthcare |
| 2 | design, blockchain, trust, supply, chain, digital, science, systems, technology, study |
| 3 | blockchain, design, science, case, information, water, market, study, systems, principles |
| 4 | design, systems, blockchain, science, information, digital, reporting, approach, technology, system |
| 5 | blockchain, information, design, systems, framework, science, digital, system, technology, management |
| 6 | blockchain, design, management, architecture, system, production, bim, iot, end, science |
| 7 | emissions, blockchain, energy, sustainable, greenhouse, gas, ghg, system, hydrogen, scope |
| 8 | real, estate, blockchain, design, transaction, science, technology, smart, commercial, conceptual |
| 9 | blockchain, chain, supply, design, smart, approach, science, gun, internal, systems |
| 10 | blockchain, design, credit, evaluation, financing, token, science, platform, proposed, market |
| 11 | blockchain, design, security, information, privacy, science, architecture, supply, framework, system |
| 12 | blockchain, information, science, design, property, solutions, technology, tax, transparency, job |
| 13 | construction, management, blockchain, system, information, project, smart, projects, chain, design |
| 14 | information, healthcare, blockchain, design, patient, sharing, science, management, system, exchange |
| 15 | blockchain, design, digital, science, construction, peer, systems, study, approach, framework |
| 16 | kyc, design, blockchain, decentralized, customer, system, science, technology, marketplace, know |
| 17 | blockchain, design, science, architecture, technology, cloud, study, business, companies, governance |
| 18 | energy, design, blockchain, chain, market, systems, government, science, block, system |
| 19 | blockchain, design, technology, science, chain, supply, management, business, framework, information |
| 20 | logistics, outbound, peer, impact, stochastic, solution, event, discrete, quantified, parameters |
| 21 | blockchain, energy, design, science, framework, trust, business, bitcoin, construction, trading |

## 4.2 Types of DSR artifacts in BT research

Although the BT research is still in its early stages, DSR researchers have begun to recognise its potential in the IS domain. Academic BT development in practice are primarily in the pilot stage, with no evidence of large-scale artifact design within the IS domains. BT researchers have followed several methodologies to develop the BT artifacts. Following DSR guidelines as a methodology for developing BT artifacts across several IS domains began in 2016 (Mougayar, 2016). The year-wise distribution of the study-corpus is illustrated in Figure 10. The study also found the presence of all five artifact types identified by Hevner et al. (2004) in the literature, as illustrated in Figure 11.

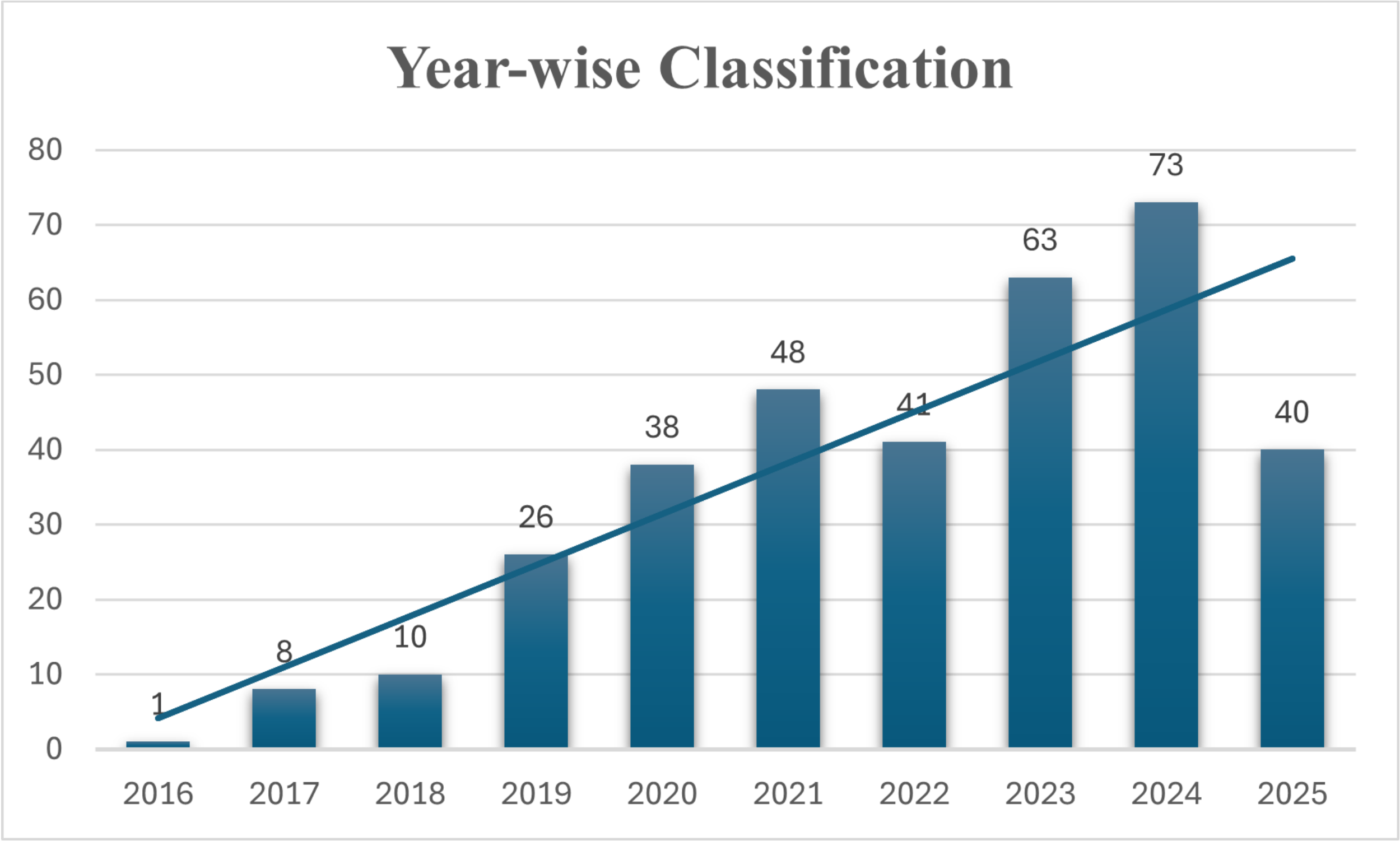

Figure 10: Year-wise classification

**Instantiation (150 studies, 43%)**: This stream of literature tackles the question*: “How should the BT applications be developed and deployed within IS domains?”* Instantiation artefacts tend to describe the building and testing of a concrete system or prototype. These artifacts enable testing, assessment, and learning about the designed artefacts' interactions and influence in real-world scenarios for users (Hevner et al., 2004). BT instantiation artifacts in the reviewed studies contributed to the development of BT systems, prototypes, tools, platforms, software, applications, experiments, and business solutions. IS domains like supply chain, cybersecurity, software engineering, education, e-governance, finance, transportation, and others have developed instantiations.

**Model (106 studies, 30%):** The Literature of this DSR type seeks to answer the question: *“How to represent an IS problem with a BT-based solution visually or conceptually?”* To provide a better understanding of BT, Models represent real-world situations, design challenges, and potential solutions. Additionally, the studies explore the impact of different design choices, helping researchers understand the problem through visual relationships within the domain. Model studies propose frameworks, architecture, relational diagrams, representations, conceptualizations, system designs, and process models. IS domains such as supply chains, smart cities, healthcare, real estate, e-government, and others have contributed to the development of the model artifact.

**Method (73 studies, 21%)**: This stream of literature deals with the question: *“How to outline a systematic way to achieve a goal or solve an IS problem using BT?”* It does so by considering possible application areas for the BT within IS domains by outlining processes or guidelines. These processes or guidelines can help solve problems and explore solution spaces. They can range from formal algorithms to informal best practices, providing a structured approach to design activities. Methods provide methodologies, approaches, processes, algorithms, guidelines, procedures, process-oriented tools, and prescriptive frameworks (Hevner et al., 2004). Several IS domains, such as finance, the energy sector, big data, software engineering, the construction sector, and the automotive industry, have explored and designed method-type BT artifacts following DSR guidelines.

**Construct (9 studies, 3%):** Construct studies answer the question: *“How does the study provide the fundamental building blocks for understanding and discussing BT research?”* Constructs provide the vocabulary and concepts to define and communicate problems and their solutions. This type of BT research introduces and defines BT terms like terminology, framework, concept, definition, ontology, classification, taxonomy, vocabulary, new concepts, theoretical foundation, variables, and measures. DSR artifacts such as constructs have been designed for domains like supply chains, finance, cybersecurity, and operational management.

**Design theories (8 studies, 3%)**: This stream of literature explores the question: *"How does the study create a set of principles and guidelines to explain and predict the design and use of BT artifacts?"* Design theory artifacts provide a comprehensive and generalised understanding of a design problem and its potential solutions. They go beyond specific cases to offer prescriptive knowledge, explaining why certain designs are practical and predicting their outcomes in various contexts. These artifacts often take the form of formal theory, principles, and prescriptive frameworks. These can guide the development of new artifacts. The type of artifact in BT design for IS research domains is less common, though it is crucial for advancing the field by providing a solid theoretical foundation for future research and practice.

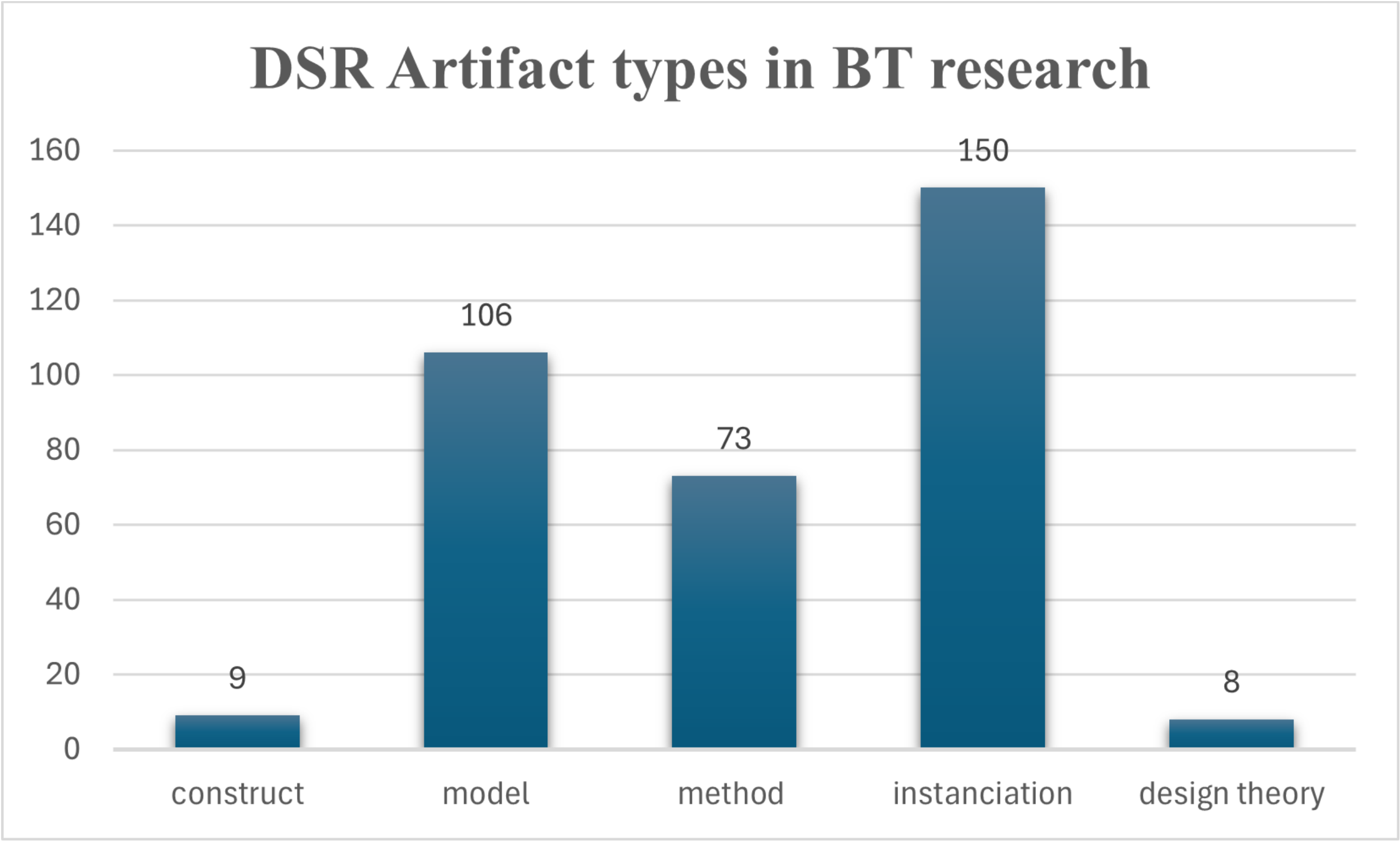

Figure 11: DSR artifact types in BT research

## 4.3 BT Research in IS domains

Among the reviewed studies, the study identified 29 unique IS domains that adopted the technology. The study identified significant BT-oriented artifacts in the Supply chain, finance, and healthcare domains. Figure 12 illustrates the total of identified IS domains that adopted BT artifact implementation. Construction industries are using BT for sustainability and project management, whereas local governments gain accountability and trust, as well as designing e-governance facilities. The software engineering sector benefits from streamlining development, collaborating with domains such as data privacy, cybersecurity, and big data. Applications were also found in real estate, automotive, agriculture, textile, and manufacturing. Beyond these, BT shows potential in environmental sustainability, water management, energy, smart cities, education, tourism, social media, evidence management, volunteer management, virtual enterprise, nuclear waste management, and emergency response.

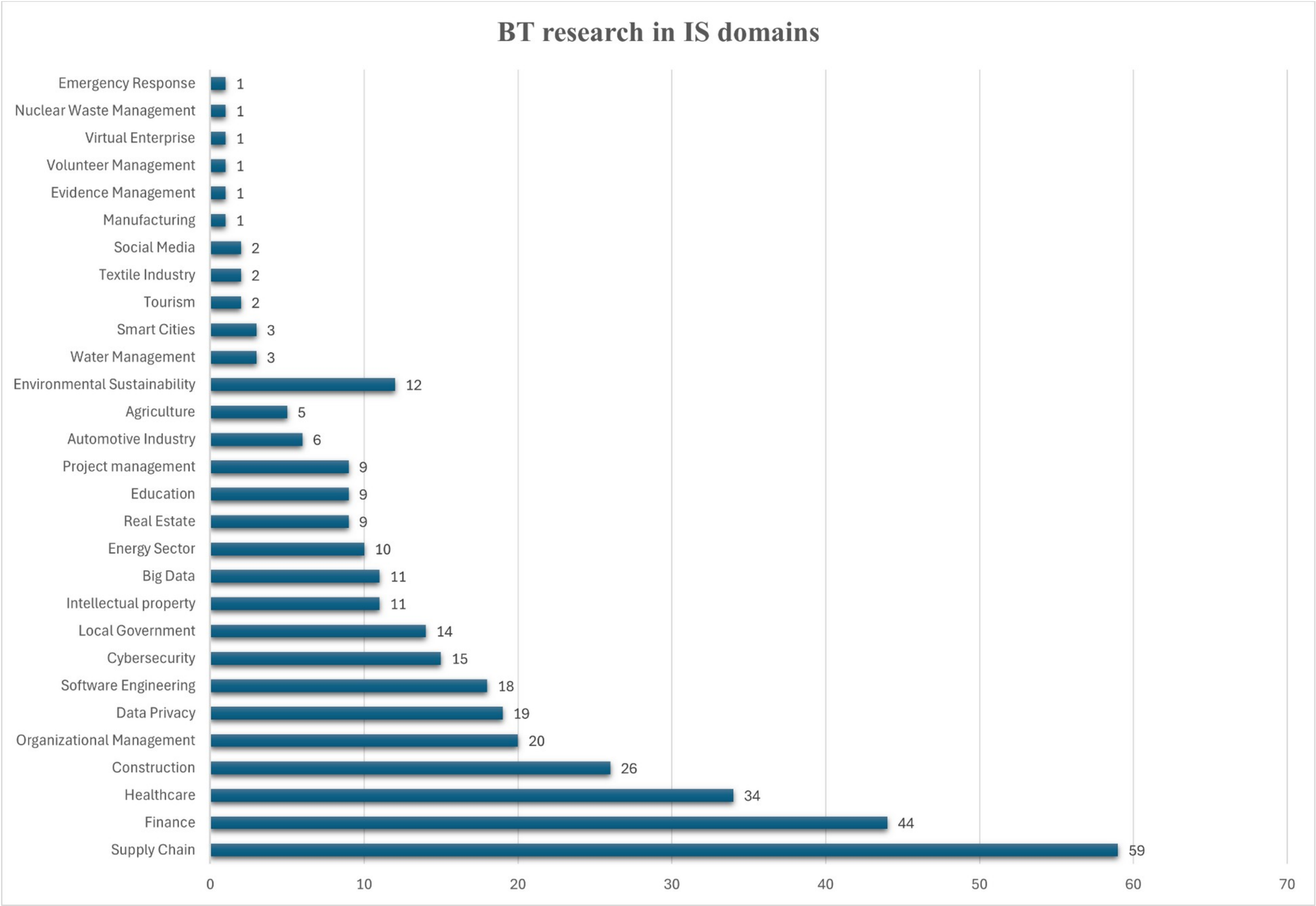

Figure 12: DSR-guided BT research in IS domains

# 5. Discussion and implications

The study revealed new insights into BT-oriented artifacts and DSR to benefit future IS researchers. By using the *IntelliAnA* framework, the study successfully identified the semantic patterns that represent the key drivers, value areas, and challenges of this technology.

## 5.1 RO1. Identify key drivers behind BT-oriented applications

Digital transformation of IS via BT is not random but driven by specific value-seeking behaviors. Sustainability emerges as a significant driver, where BT is leveraged to improve information management, transparency, and traceability and circular economies (Du et al., 2025). This is evident in recycling processes (Du et al., 2025; Lin et al., 2024), green energy initiatives, and carbon emission accountability (Diniz et al., 2021; Alotaibi et al., 2024). Trust is another core driver, enabling a "shared source of truth" (Große et al., 2024). Transparency ensures verifiability and accessibility of information across IS domains for consumers and regulators (Alotaibi et al., 2024). Advances in blockchain research suggest that data privacy can also be maintained through abstraction (Abdullah et al., 2024)

## 5.2 RO2. Determine the areas where BT can offer enhanced value for IS research

BT-oriented applications significantly enhance data security by providing a tamper-proof and immutable record-keeping system (Awuson-David et al., 2021). For Cyber Physical Systems (CPS), BT secures operations against malicious attacks through customised consensus mechanisms (Liang et al., 2023). BT is also a powerful tool for preventing fraud, making it computationally infeasible to falsify data (Notheisen et al., 2017). As a decentralised cybersecurity framework, it fosters secure management across distributed parties. BT offers enhanced operational traceability and interoperability within cross-domain operation (Uyar et al., 2025; Keller et al., 2024). In healthcare, one of the three leading domains identified in this study, large-scale cloud and mobile innovations have long been used to support community healthcare, particularly in developing nations (Miah, 2017), and BT-oriented artifacts extend this line of work with secure, shared record-keeping.

## 5.3 RO3. Examine the challenges and barriers to the wider design of BT within the IS research

### *5.3.1 Technical challenges to BT-oriented application design*

BT poses barriers to large-scale design due to scalability and performance limitations. Public blockchain transactions suffer from low throughput and high latency compared to traditional banking. The increased size of databases introduces the “bloat problem”, impacting speed and storage. This can prevent small-scale miners from operating, leading to centralised governance issues. Additionally, seamless interoperability between different blockchains and legacy systems remains a bottleneck. Unique governance rules and data formats across networks create fragmentation and cross-chain integration problems. While BT architecture is computationally secure, Application Programming Interface (API) integration and bespoke programming can introduce vulnerability. Finally, the high energy consumption of PoW consensus raises sustainability concerns,hindering the scaling of pilot projects.

### *5.3.2 Organisational and User Challenges*

Beyond the technical challenges, there remains a distinct set of organisational and user challenges for BT research in various IS domains. High initial investment costs associated with BT application design can incur heavy implementation costs for smaller organisations, despite the BT potential for long-term cost reduction. There remains a scarcity of highly trained researchers, designers, and developers with BT expertise, which charges considerable incentives for talent acquisition and retention. Besides, the lack of mature, standardized tools and infrastructure, as well as an underdeveloped ecosystem, imposes considerable costs on organisations. Several organisations lack clear, established internal policies that result in poor usage, application, and governance of BT design within their operations, leading to ambiguity and under-systematic implementation. Research on information governance shows that its success depends on factors such as user expertise, funding, technology, organisational facilities, and security (Muhammad et al., 2022), factors that BT design projects also need to address.

### *5.3.3 Regulatory and legal challenges to BT-oriented application design*

In international trade operations, the lack of a clear and comprehensive regulatory framework for BT results in complex ambiguity regarding the laws applicable to the transactions. The novelty and rapid evolution of technology also pose a general lack of established industry standards and generalised global guidelines, hindering widespread BT application design, causing pioneer organisations to face unknown legal exposure, and demotivating potential BT designers from implementing. Moreover, BT’s pseudonymous nature, in which identities are concealed behind wallet addresses, poses significant challenges for regulators who enforce crucial Anti-Money Laundering (AML)/Counter-Terrorism

Financing (CTF) requirements. Globally accepted AML/CTF regulations are yet to be developed, which can enable generalised BT application design.

### 5.4 RO4. Outline key components for a future research agenda focused on BT in IS

From the DSR perspective, the design of BT applications currently lacks standardised theoretical governance. While technical feasibility is often addressed, the socio-technical transformation remains fragmented. Researchers must now utilize design science to develop generic frameworks for organizational governance, legal compliance, and BT education. Specifically, the convergence of BT, AI, and IoT represents the next frontier of digital transformation. Future DSR agendas should focus on how these technologies interact to create autonomous agents for real-time data management, and moving IS research toward efficient, cross-border, and transparent operational environments. While the multi-dimensional challenges in BT application design for IS domains remain underdeveloped and fragmented, researchers could leverage design science knowledge to develop and deploy standard frameworks for organisational governance, legal, BT education, and BT application design. These generic design frameworks can then be utilized in domain-specific and cross-domain contexts. This study has outlined some key future BT research agendas that can follow design science guidelines to contribute to the widespread design of BT in IS domain-specific and cross-domain environments.

## 6. Conclusion

This study examined the landscape of DSR-guided BT applications in IS research. Through a semantic analysis of academic literature, the study identified the primary factors driving the deployment of this emerging technology. However, the digital transformation of IS via BT presents as many challenges as it solves. The study identified critical bottlenecks in scalability, interoperability, and regulatory compliance. The contribution has been to organise the scattered literature using an automated NLP approach (*IntelliAnA*), providing a clear roadmap for future researchers. From a managerial perspective, these findings help practitioners look beyond the hype of cryptocurrency to understand BT’s true potential for organisational innovation. Future research should continue to monitor these semantic trends as the technology matures, moving from pilot DSR projects to widespread, integrated digital transformation solutions.

From a design perspective, this study provides practitioners and scholars with valuable insights into choosing a use case that addresses an IS design challenge, operationalising the preferred blockchain IS design mode, and addressing legal and governance issues for long-term sustainability. Finally, although considerable care was taken in selecting the search terms used in the study, the authors acknowledge that their choices may have excluded certain blockchain articles from this analysis. Blockchain development remains in its early stages, so the study’s discussion of future research opportunities is primarily conceptual. While conceptualisation is vital for understanding related blockchain observations, future research should closely monitor BT developments and incorporate more empirical evidence into the various research strands the study has identified. Revisiting this area and conducting another intelligent analysis once BT research matures as an IS technology would be beneficial.

# Conflict of interest

The authors declare that the research was conducted in the absence of any commercial or financial relationships that could be construed as a potential conflict of interest.

# Data Access statement

The original contributions presented in the study are included in the article/Supplementary Material, further inquiries can be directed to the corresponding author.

# Author contributions

RS: Conceptualization, Formal Analysis, Investigation, Methodology, Writing – original draft. SM: Methodology, Project administration, Supervision, Validation, Writing – review and editing.

# Funding

The authors declare that no financial support was received for the research and/or publication of this article.

# Appendices

# Appendix A

Table A1: Design Science BT research studies in Supply chain domain

| Authors | Artifact Types | Features | Key Findings |
| --- | --- | --- | --- |
| Heess et al., 2024 | construct | Supply Chains, Trust, Low-Carbon Hydrogen<br>Sustainability, Data Privacy | Conceptualizes digital passports for hydrogen products to improve trust, carbon footprint tracking, and data sharing. |
| Greiner et al., 2024 | model | Supply Chain, Governance | A governance model is developed, outlining essential principles and requirements for effective implementation and value creation of blockchain-based traceability systems in supply chain consortia. |
| Santos et al., 2024 | model | Organic Beverages, Supply Chain | Strategic models are provided to effectively monitor the value chains of organic beverages, enabling better management and control. |
| Uyar et al., 2025 | model | Traceability, Frozen Food, Supply Chain | A conceptual design for a blockchain-enabled compliance architecture is presented to enhance traceability and certification within frozen food supply chains. |
| Antunes et al., 2024 | model | Digital Twins, Transportation, Logistics, Dry Ports | An initial proposal for a high-level reference architecture for developing Dry Port's Digital Twins is presented, confirming the suitability of the ArchiMate language for such modeling and assisting in the adoption of key technological enablers |
| Gong et al., 2024 | model | Supply Chain Management (SCM), | The BESGI framework improves secure ESG data handling by linking AEC-ESG indicators to construction activities and using blockchain, enhancing |
| | | Construction Projects, ESG Data Management | usability and reducing labor costs. |
| Alacam & Sencer, 2021 | model | Trucking Industry, Logistics, Supply Chain | The proposed blockchain-based system architecture eliminates brokers while preserving their responsibilities, fostering collaboration, scalability, and privacy. |
| Alves et al., 2022. | model | Textile and Clothing Industry, Supply Chain, Sustainability | Decentralized system architecture enables transparent tracing of sustainability indicators using blockchain and smart contracts. |
| Boison et al., 2022 | model | Port Supply Chain Industry | Novel framework evaluates legal, technological, and cultural factors affecting smart contract adoption and enforceability. |
| Corazza et al., 2023 | model | Supply Chain, Sustainability, Carbon Info | Conceptualizes blockchain use-cases to improve carbon-related data reliability and transparency in supply chains. |
| Steynberg et al., 2022 | model | Logistics, Supply Chain, Industry 4.0 | Improves transparency and information availability in outbound logistics processes. |
| Albizri & Appelbaum, 2021 | model | Supply Chain, Smart Contracts, Auditing, IoT | Mitigates Oracle Paradox using BPM model with IoT as third-party Oracle in smart contracts. |
| Imeri et al., 2019 | model | Supply Chain, Trust, Info Sharing | Proposes models to enhance stakeholder trust using blockchain technology. |
| Asprion et al., 2019 | model | Supply Chain, Smart Contracts, DLT | Token-flow supply chains modeled with colored Petri-nets to transform supply chain innovation performance. |
| Schulz & Freund, 2019 | model | Supply Chains, CPS, DLT | Model integrates blockchain and CPS for scalable, secure supply chains. |
| Jardim et al., 2021 | model | SCM, Innovation, Diffusion | Identifies nine adoption drivers, split into Challenges and Incentives. |
| Greiner et al., 2024 | model | Supply Chains, Sustainability, Digital Product Passport, Governance | Proposes Digital Product Passport using blockchain consortia for traceable and verifiable sustainability data exchange. |
| Abdallah & Nizamuddin, 2023 | model | Pharma Supply Chain, Transparency, IoT | Tracks pharma sales using Ethereum and IoT, enabling secure, transparent, and automated product delivery. |
| Santos et al., 2024 | model | Organic Beverages, Supply Chain, Sustainability | Provides blockchain models for monitoring organic beverage supply chains across multiple regions. |
| Nofal et al., 2024 | method | Supply Chain Management | A strategic roadmap framework is developed, providing guidelines for leveraging blockchain to enhance transparency, traceability, and trust across supply chain operations. |
| Alotaibi et al., 2024 | method | Carbon Emissions Accounting, Sustainability, Supply Chains, ESG Reporting | A blockchain-based framework is developed that integrates automated data collection, verification, and analysis to enable precise tracking of carbon emissions, enhance ESG compliance, and improve reporting accuracy in supply chains. |
| Greiner et al., 2024 | method | Data Exchange, Supply Chains, Sustainability | Research proposes a system-independent Digital Product Passport, enabled by a blockchain consortium and a public blockchain interface, to ensure reliable, |
| | | | traceable, and interoperable data exchange for sustainability in global supply chains. |
| Risso et al., 2024 | method | SCM, Supply Chain Traceability, Simulation | Introduces a hybrid simulation framework to evaluate blockchain-based traceability systems across supply chains. |
| Henry et al., 2022 | method | Logistics Procurement, Supply Chain | Blockchain-based system improves efficiency and allocation; provides design guidance for procurement mechanisms. |
| Kofos et al., 2022 | method | Circular Economy, Policy, Supply Chain | Assesses CE system visibility and identifies data gaps in blockchain-enabled monitoring systems. |
| Schinle et al., 2020 | method | Supply Chain, DLT, Privacy | Hyperledger Fabric PoC enables trade secret protection in selective info disclosure from traceability systems. |
| Nærland et al., 2018 | method | Shipping, Risk, Smart Contracts | Reduces uncertainty by using smart contracts for Bill of Lading and similar docs. |
| Imeri et al., 2018 | method | SCM, Transport, Data Security | Improves trust and secure info sharing via blockchain-based design strategies. |
| Krämer, et al., 2025 | method | Shared Manufacturing, Smart Contracts, Production Supply, Transparency, Ethereum Networks | Introduces a simulation model and time-lapse approach for evaluating smart contracts in Ethereum networks; supports scalable testing for industrial use. |
| Lautenschlager et al., 2025 | instantiation | Construction, Supply Chain | The developed decentralized infrastructure for digital delivery invoices effectively addresses competition in construction supply chains by balancing data transparency with privacy concerns. |
| Helo et al., 2025 | instantiation | Operations Management, Supply Chain Management | A sample implementation demonstrates the practical utility of non-fungible tokens (NFTs) in operations and supply chain management contexts. |
| Basheer et al., 2024 | instantiation | Material Management, Construction Projects, Supply Chain Management | A blockchain-based decentralized material management system, integrating EOQ with smart contracts, enhances traceability, transparency, and efficiency in construction supply chains while reducing disputes and costs. |
| Dounas et al., 2024 | instantiation | Supply Chain, Architecture, Additive Manufacturing,3D Printing | A blockchain-to-additive manufacturing pilot prototype is developed, establishing a direct, tamper-proof, and secure link between designs, blockchain networks, and 3D printers for decentralized and efficient architectural fabrication. |
| Azevedo et al., 2023 | instantiation | Traceability, Supply Chain, Food Supply Chain | An integrated supply chain system, including an Ethereum Smart Contract and a PKI-based certificate authentication system, is proposed and demonstrated to provide decentralized and trustful assurance of product provenance, chain of custody, and traceability. |
| Pytel et al., 2024 | instantiation | Supply Chain, Enterprise Resource Planning (ERP), Manufacturing, Customer Relations | A novel token-based recall communication system, integrating ERP systems and blockchain technology, significantly improves recall coordination, traceability, and co-value creation between manufacturers and customers. |
| Vasanthraj et al., 2025 | instantiation | Logistics, Australia<br>Milk Supply Chain, Food | A blockchain, IoT, and cloud-integrated framework is proposed, with a proof of concept developed, to enhance visibility and reduce costs in an Australian |
| | | Safety | milk supply chain, demonstrating a high return on investment. |
| Wu et al., 2022 | instantiation | Modular Construction, Logistics, Supply Chain | Improves traceability and accountability with incentive-based blockchain supervision in cross-border modular construction. |
| Liu et al., 2023 | instantiation | Supply Chain Management | Demonstrates superior security and efficiency for blockchain-based SCM addressing information asymmetry. |
| Madhwal et al., 2022 | instantiation | Supply Chain, Logistics, Performance Measurement | Improves delivery process efficiency; reduces transaction costs, requiring more development for complex metrics. |
| Folha et al., 2022 | instantiation | Food Delivery, Logistics | Decentralized model improves cost and conflict resolution via peer-to-peer food delivery system. |
| Precht & Marx Gómez, 2022 | instantiation | International Trade, Logistics, SCM | Enhances eBoL privacy and feasibility using private blockchain. |
| Kölbel & Ahmed Zekri, 2023 | instantiation | Digital Marketplaces, B2B, Supply Chain | Presents marketplace design meta-requirements and a working prototype. |
| (Carvalho & Karimi, 2021) | instantiation | SCM, Forecasting Incentives | Aligns news vendor-forecaster interests via smart contract with scoring rule. |
| Radonic et al., 2020 | instantiation | Shipping Container Management, | Reduces repositioning costs and enables container sharing with blockchain and new design principles. |
| | | Sustainability | |
| (Lohmer et al., 2021) | instantiation | Supply Chains, Data Sovereignty | Ethereum-based application shows blockchain can improve master data sharing at scale. |
| (Malešević et al., 2020) | instantiation | Supply Chain, Labels, DLT | DLT artifacts promote decentralization and privacy but lack strong economic value. |
| (Cao et al., 2020) | instantiation | Beef Supply Chain, Traceability, Consumer Trust, Cross-Border Trade (Australia-China) | Developed and tested a blockchain-based prototype identifying new features for a human-machine reconcile mechanism that enhances consumer trust by enabling shared responsibilities in delivering credentialed traceability data. |
| (Reimers et al., 2019) | instantiation | Automotive Manufacturing, Supply Chain, Internet of Things (IoT), Traceability, Production Transparency | Demonstrates integration of blockchain and IoT for supply chain transparency, data collection from sensors, data integrity, and traceability. |
| (Guggenberger et al., 2020) | instantiation | Supply Chain Management, Vendor Managed Inventory (VMI), Information Sharing, Decentralization | Designs a software prototype with Hyperledger Fabric and a decentralized information hub model to facilitate interorganizational information sharing. |
| (Loke & Ann, 2020) | instantiation | Food Supply Chain, Food Traceability, Food Fraud Prevention, Location Data | Presents practical design criteria and a blockchain prototype to reduce location fraud and improve food traceability. |
| | | Integrity | |
| (Guerreiro et al., 2020) | instantiation | Business Process Control, Food Supply Chain, Car Registration, Decentralization, Trust | Reports on blockchain implementations in food supply chain and car registration, examining modeling language appropriateness (DEMO and BPMN). |
| (Papantoniou & Hilton, 2021) | instantiation | GeoBlockchain, Land Ownership, Supply Chain | Defines GeoBlockchain and demonstrates enterprise prototypes combining blockchain and geospatial tech for traceable transactions. |
| (Schnelle & Kersten, 2024) | instantiation | Maritime Logistics, Tracking, Supply Chain Digitalization | Develops artifact based on interoperability, decentralization, and confidentiality principles for logistics information flow. |
| (Wester & Otto, 2021) | instantiation | Logistics, Freight Exchange, Privacy, Scalability | Implements a decentralized freight marketplace addressing public blockchain challenges in logistics. |
| (Martins et al., 2020) | instantiation | E-Procurement, Reverse Auctions, Supply Chain | Propose Ethereum-based customer-driven e-marketplace automating processes to reduce costs and delays. |
| (Buyssens & Viaene, 2023) | design theory | Natural Resource Management, Sustainable Supply Chain and Operations | Identifies sustainable affordances of blockchain platforms and codifies them into design principles for water trading platforms. |
| (Schmidt & | design theory | Supply Chain | Presents six propositions on how blockchain reduces opportunistic behavior |
| Wagner, 2019) | | Management, Transaction Cost Theory | and uncertainty in supply chains. |

Table A2: Design Science BT research studies in finance domain

| **Authors** | **Artifact Types** | **Features** | **Key Findings** |
|---|---|---|---|
| (Treiblmaier, 2022) | construct | Cryptocurrency, Financial Systems, Research Methodology | Identifies three Bitcoin scenarios and derives research questions to guide behavioral and design science research. |
| (Diniz et al., 2018) | construct | Digital Currencies, Financial Systems | Classifies DCCs by governance, architecture, and usage into four distinct platform groups. |
| (Bria et al., 2024) | model | Cultural Context (Timor-Leste), Financial Transactions, Social Transactions | A blockchain-based data security framework is proposed to enhance the integrity and reliability of dowry payment transactions by addressing disputes, fraud, and financial exploitation. |
| (Lin et al., 2025) | Model | Fraud Prevention, Company Internal Control, Sales and Purchasing Cycle | A conceptual framework is proposed to enhance internal control systems in the sales and purchasing cycle by leveraging blockchain, smart contracts, oracles, and IoT to prevent fraud and improve operational performance. |
| (Kölbel et al., 2024) | Model | Venture Capital, Decentralization, Web3, Blockchain Governance | An exploratory framework is developed through a multiple-case study to structure the understanding of tokenized decision-making and venture capital investments in Web3 projects, addressing power concentration in these ecosystems. |
| (Exter & Radosavljevic, | Model | Commercial Real Estate, Financial Transactions | A conceptual model leveraging Ethereum blockchain and tokenization is proposed for commercial real estate to reduce transaction costs and improve |
| 2024) | | | efficiency by enabling informationally symmetrical transactions among intermediaries in an open real estate market. |
| (Centobelli et al., 2021) | Model | Accounting, Fraud Detection | Proposes a scalable conceptual blockchain framework addressing technical and non-technical challenges in accounting. |
| (Ostern & Riedel, 2020) | Model | Financial Services, ICOs, Regulatory Compliance, KYC | Blueprint enforces KYC via blockchain, reducing fraud and compliance costs. |
| (McCallig et al., 2019) | Model | Financial Accounting, Audit, IS | Uses multiparty security, network analysis, and blockchain for credible, immutable financial reporting. |
| (Dixit & Norta, 2018) | Model | P2P Commerce, Smart Contracts, AI | BDI-based multi-agent system yields flexible, autonomous blockchain smart contracts. |
| (O’Leary, 2019) | Model | Accounting, SC, Virtual organisations | Proposes a ‘blockchain-like’ system using distributed DBs for data control. |
| (Fridgen et al., 2021) | Model | International Trade Finance, Banking, Disintermediation, Business Process Re-engineering (BPRE) | Evaluates blockchain-based trade finance approaches, favoring hybrid models that blend transparency and institutional advantages. |
| (Appelbaum & Nehmer, 2019) | Method | Accounting, Cloud, Audit | Guidelines address audit concerns in permissioned cloud-based blockchain systems. |
| (Fridgen et al., 2021) | Method | Trade Finance, Disintermediation | Hybrid BPRE approach balances blockchain benefits with bank mediation roles. |
| (Janiesch et al., 2022) | Method | Wi-Fi Sharing, Scalability, Payment Channels, | Proposes architecture and principles for blockchain-based Wi-Fi sharing using payment channels for better accounting and user satisfaction. |
| | | Security | |
| (Moyano & Ross, 2017) | Method | KYC, Financial Institutions, DLT, Onboarding, Cost Reduction | Proposes a DLT-based system for shared KYC verification, reducing costs and improving onboarding experience and transparency. |
| (Guggenberger et al., 2023) | Instantiation | Capital Markets, Equity Crowdfunding, Financial Technology | An equity token prototype for crowdfunding is designed, developed, and evaluated, demonstrating how blockchain-based equity tokens can improve efficiency, transparency, and interoperability while meeting regulatory requirements. |
| (See et al., 2024) | Instantiation | Simulation, Financial Systems, Payment Systems | PSSimPy, a Python-based simulator for Large-Value Payment Systems, is constructed and implemented, providing a sophisticated tool for analyzing financial system behaviors with an emphasis on modularity, accessibility, and data privacy. |
| (Dashkevich et al., 2024) | Instantiation | Liquidity Management, Fraud Prevention, Financial Reporting, Accounting | The Blockchain Financial Statements (BFS) system, a blockchain-based accounting prototype, successfully automates the transformation of transactional data into real-time, tamper-proof financial statements, enhancing transparency and efficiency in financial reporting. |
| (Cisar et al., 2025) | Instantiation | Financial Technology, Bond Markets, Corporate Finance | A bond prototype developed on the Ethereum blockchain highlights the capability of blockchain-based bond markets to reduce transaction costs across asset specificity, uncertainty, and transaction frequency. |
| (Guggenberger, et al., 2023) | Instantiation | Cross-organizational Systems, Identity Management, E-commerce | A self-sovereign identity system leveraging blockchain is designed, implemented, and evaluated to improve verification processes for certifying retailer tax attributes in cross-organizational settings |
| (Silva et al., 2023) | Instantiation | Public Sector Auditing, Governmental Investment, Public Expenditure | A prototype using Polygon blockchain improves efficiency, transparency, and audit quality in public sector investment. |
| (Brender et al., 2023) | Instantiation | Risk Management, Corporate Governance, Audit and Control | The blockchain-based control framework (BBCF) can redefine the scope of audit and control practices, moving them from static to more dynamic roles and fostering inclusive interaction among governance actors. |
| (Gupta et al., 2023) | Instantiation | Crowd funding, Social Enterprise, Finance | Addresses security and trust gaps for funding socially responsible projects using blockchain. |
| (Jensen et al., 2023) | Instantiation | Financial Sector, Compliance, Data Reporting | Automates compliance reporting via near real-time DLT data collection and enrichment. |
| (Weerawarna & Miah, 2023) | Instantiation | Remittance, Financial Transactions, Decision Support | Enables real-time remittance monitoring with predictive ML analytics to enhance decision-making and security. |
| (Cu et al., 2023) | Instantiation | Property Ownership, Banking, IS | Improves property information believability and traceability using irreversible blockchain records. |
| (Molnár et al., 2023) | Instantiation | Finance, Insurance, BPM | Improves claim and credit processes using blockchain BPM patterns and web implementation. |
| (Ross & Jensen, 2019) | Instantiation | Finance, Capital Markets, Tokenization | Tokenizes assets to improve post-trade efficiency and meet processing requirements. |
| (Hyvärinen et al., 2017) | Instantiation | Public Sector, Tax, Fraud | Mitigates double taxation fraud via a blockchain-based prototype for public agencies. |
| (Carvalho & Karimi, 2020) | Instantiation | Crowdsourcing, Forecasting, Incentives | Smart contracts serve as escrow for transparent, trusted forecaster compensation. |
| (Schweizer et al., 2017) | Instantiation | FinTech, Social Business | Enables sustainable models by replacing intermediaries but raises new challenges. |
| (Beck et al., 2016) | Instantiation | Cryptographic Transactions, Trust-Free Systems, Payment Solutions, Scalability | Develops a blockchain-based payment prototype showcasing the potential of trust-free systems, while noting scalability and volatility issues. |
| (Notheisen, Gödde, et al., 2017) | Instantiation | Stock Trading, Decentralized Markets, Intermediary-Free Transactions | Builds framework and prototype for decentralized stock trading, showing feasibility and highlighting limitations. |
| (Zeiß et al., 2024) | Instantiation | Banking, DeFi, SECI Framework, E-Learning, Digital Transformation | Combines SECI with e-learning to train bank employees in DeFi, strengthening organizational knowledge and resilience. |
| | | | |

Table A3: Design Science BT research studies in healthcare domain

| Authors | Artifact Types | Features | Key Findings |
| --- | --- | --- | --- |
| (Elvas et al., 2025) | Model | Artificial Intelligence, Healthcare, Remote Patient Monitoring | A framework of shared Artificial Intelligence services with a new data fusion process is proposed to provide a secure environment for remote monitoring of chronic disease patients, aiming to reduce hospital workload. |
| (Suakanto et al., 2024) | Model | Asset Management, Indonesia, Healthcare, Vaccine Distribution | A conceptual model and architectural design for a blockchain-based vaccine distribution system integrated with IoT devices are developed to ensure transparent, accountable, and optimally monitored vaccine distribution in Indonesia. |
| (Aldamaeen et al., 2023) | Model | Healthcare (PHRs) | Identifies 33 requirements and develops a Hyperledger Fabric-based architecture to ensure privacy, traceability, and access control for PHRs. |
| (Sapparam & Bharathi, 2023) | Model | Public Health and Technology Adoption | Creates a four-step Decision Model for adopting blockchain in community health with evaluation criteria. |
| (Aldamaeen et al., 2021) | Model | Healthcare, Data Privacy, Identity Management | Enables secure, decentralized health data ownership and control by patients. |
| (Wickramasinghe et al., 2023) | Model | Healthcare, Data Security | Addresses secure health data sharing with a private blockchain platform and architecture. |
| (Muofhe et al., 2019) | Model | Healthcare, IoT, Patient Records | Integrates IoT and blockchain to enhance data capture and health record reliability. |
| (Beinke et al., 2019) | Model | EHRs, Healthcare, Data Security | Five-layer blockchain architecture for secure, automated, and traceable EHRs aligned with stakeholder needs. |
| (Hyla & Pejaś, 2019) | Model | eHealth, Security, Access | Ensures off-chain integrity and compliance with deletion needs in healthcare. |
| (Rimsan et al., 2020) | Model | COVID-19 Tracking, Global Healthcare, Public Safety, Data Privacy, Smart Contracts | Proposes a novel blockchain-based framework for global tracking of infected/tested patients, integrating data via smart contracts to enable early detection, privacy, and decision support. |
| (Kasten, 2020) | Model | Cancer Registries, Data Quality, Healthcare Data Management, Public Health | Proposes a system framework using blockchain to identify and alert users of inconsistencies in cancer registry data, improving research accuracy. |
| (Zhang et al., 2018) | Model | Precision HealthCare, Informed Consent, Patient Opt-in, Data Security, Privacy | Introduces blockchain-based architecture to improve patient opt-in and trust for precision healthcare data sharing. |
| (Alhajri et al., 2022) | Model | Healthcare, Fitness Data, Consent Management, Data Privacy, Wearable Devices, GDPR Compliance | Presents a dynamic, decentralized blockchain consent architecture ensuring legal compliance and fitness data privacy. |
| (Morande & Del Vacchio, 2022) | Method | Healthcare | Blockchain technology can help the healthcare sector develop 'digital trust' and protect patient privacy, leading to mutual benefits like precision medicine and targeted research through value co-creation. |
| (Schlatt et al., 2022) | Method | Healthcare (e-prescription management) | Develops a blockchain and digital wallet-based e-prescription system enhancing data control, security, and interoperability. |
| (Bunia et al., 2024) | Instantiation | Healthcare, Transportation | The SCeFSTA system provides a fair, secure, and transparent blockchain-based auction solution for healthcare transportation, demonstrated to the first responder community. |
| (Masood & Faridi, 2024) | Instantiation | Vaccination, Healthcare, Public Health | A blockchain-based vaccine tracking and certificate system prototype was developed, tested across various networks, and benchmarked, demonstrating its potential to significantly enhance trust and efficiency in the vaccination process. |
| (Liang et al., 2024) | Instantiation | Cybersecurity, Identity Management, Telehealth, Healthcare | A blockchain-integrated telehealth prototype is designed and implemented to provide decentralized identity management and trustworthy communication with token-based access control, demonstrating improved security, privacy, and efficiency in telehealth services. |
| (Anderson et al., 2023) | Instantiation | Consent Management, Data Privacy, Healthcare, Health Information Exchange | A blockchain prototype facilitates seamless, secure, self-managed patient consent across providers and exchanges. |
| (Ncube et al., | Instantiation | Financial Transactions, | An Ethereum-based system using smart contracts ensures secure, transparent |
| 2024) | | Healthcare Insurance, Fraud Detection | claims processing and fraud prevention. |
| (Sandhu et al., 2024) | Instantiation | Interoperability, Data Security, Healthcare, Health Information Exchange | The B-HIES system combines private blockchain and ontology mapping to enable secure, interoperable patient data sharing. |
| (Almukhlifi et al., 2025) | Instantiation | Healthcare | The developed SEHFUAIBC framework, combining AI and blockchain, provides crucial hybrid security techniques for protecting e-health records from unauthorized access. |
| (Al-Khasawneh et al., 2024) | Instantiation | Healthcare | The proposed blockchain framework enhances transparency and security in healthcare information management by providing secure and private storage for electronic health records. |
| (Liang et al., 2023) | Instantiation | Healthcare (Predictive and Fairness) | The innovative design solution using federated learning and blockchain, with a unique distributed architecture, effectively addresses privacy, security, prediction accuracy, and scalability challenges to improve fairness and equity in predictive healthcare. |
| (Subramanian, 2023) | Instantiation | Healthcare (Patient Data) | A decentralized marketplace for patient-generated health data, built with smart contracts and IPFS, can improve data quality, availability, provenance, privacy, access, auditability, and security compared to centralized systems. |
| (Subramanian & Subramanian, 2022) | Instantiation | Healthcare, Digital Pathology | Prototyped system improves secure digital pathology by combining NFTs with decentralized storage. |
| (Sengupta & Subramanian, 2021) | Instantiation | mHealth, Healthcare, Pervasive Computing | Provides full user control over mHealth data ensuring privacy and HIPAA compliance. |
| (Abbate et al., 2022) | Instantiation | Healthcare, EHRs | Enhances secure data sharing and therapy monitoring while ensuring privacy in distributed databases. |
| (Hasselgren et al., 2021) | Instantiation | Virtual Healthcare, Trust, Info Security | VerifyMed platform uses Ethereum for trusted patient-caregiver communication. |
| (Makubalo et al., 2020) | Instantiation | Healthcare, Patient-Centered Care | Demonstrates a mobile prototype supporting patient-managed data access and sharing. |
| (Meier et al., 2020) | Instantiation | Healthcare, Access Control, PHRs | OSHealthRec prototype with 3 design principles improves secure access to PHRs. |
| | | | |

Table A4: Design Science BT research studies in construction domain

| **Authors** | **Artifact Types** | **Features** | **Key Findings** |
|---|---|---|---|
| (Ma et al., 2024) | Model | Sustainability Construction Waste Management | A novel blockchain-enabled framework and a six-layer system architecture are developed to advance information management for sustainable and efficient construction and demolition waste management. |
| (Elghaish et al., 2023) | Model | Construction, Circular Economy, SCM, BIM | Supports reuse and collaboration with secure component tracking and BIM integration. |
| (Lu et al., 2021) | Model | Construction, Government Supervision, Public Administration | Dual-layer blockchain model enables secure, tamper-proof governmental supervision without routine disruption. |
| (Wang, 2019) | Model | Construction, Supply | Explores blockchain-enabled SCM using business model theory and design |
| | | Chain, Smart Contracts | science. |
| (Tezel et al., 2021) | Model | Construction SCM, Project Financing, Tendering, Tokenization | Demonstrates Ethereum-based prototypes for construction SCM, identifying domain-specific challenges and benefits. |
| (Ahmadisheykhsarmast et al., 2023) | Model | Construction Tendering, Smart Contracts, Decentralized Storage | Demonstrates a blockchain-based tendering system improving transparency, automation, and trust using smart contracts and storage. |
| (Lautenschlager et al., 2025) | Method | Supply Chain Management, Construction Industry | A blockchain architecture tailored for the construction industry is designed with implementation guidelines to manage competition dependencies and protect sensitive information in competitive digital supply chains. |
| (Lu et al., 2025) | Method | Construction Projects, Blockchain-as-a-Service (BaaS) | An agile blockchain as a service (aBaaS) framework is developed that supports flexible, agile, and cost-effective blockchain design, deployment, and operation for construction projects. |
| (Lin et al., 2024) | Method | Environmental Sustainability, Construction, Waste Management, Recycling | A blockchain-driven framework is developed to address information asymmetrical, supervision gaps, and incentive issues in construction waste recycling and reuse, promoting information sharing, comprehensive government oversight, and effective incentive mechanisms. |
| (Lu et al., 2025) | Method | Construction Projects, BaaS, Agile Development, Cost-Effectiveness | Proposes an agile BaaS framework with modular design and visualization, demonstrating flexibility and cost-effectiveness. |
| (Wu et al., 2025) | Instantiation | Contract Management, Construction Projects, Payment Management | A blockchain smart contract-enabled prototype system is developed that effectively resolves power imbalance problems in construction payments by facilitating transparent, decentralized, and self-enforceable decisions. |
| (Wang et al., 2025) | Instantiation | Cyber-Physical Systems, Intelligent Buildings, | The "no1s1" prototype, a blockchain-based smart meditation cabin, demonstrates that a building can autonomously manage access, finances, and |
| | | Building Automation | operation with minimal human oversight, embedding ownership and agency into the building itself. |
| (Wu et al., 2022) | Instantiation | Construction (Modular) | The developed blockchain-enabled IoT-BIM platform (BIBP) avoids single points of failure in IoT networks and ensures the provenance of BIM modifications with reduced storage costs in off-site modular construction management. |
| (Wu et al., 2023) | Instantiation | Construction, Circular Economy | The blockchain NFT-enabled waste material passport framework is feasible and can enhance information transparency, prevent duplicate issuance, improve trading efficiency, and secure transaction records for construction waste materials. |
| (Wu et al., 2022) | Instantiation | Construction (Onsite Modular) | The prototype system, utilizing blockchain's consensus mechanism, significantly improves the accuracy of information sharing in the onsite assembly of modular construction by allowing project participants to endorse module and assembly information. |
| (Wu et al., 2022) | Instantiation | Construction (Tower Cranes) | Blockchain-enabled framework automates and secures crane safety inspections. |
| (Xu et al., 2023) | Instantiation | Construction, Supply Chain, Food Industry | The four-layer framework integrates IoT and blockchain to ensure construction material provenance with secure, traceable data. |
| (Pradeep et al., 2021) | Instantiation | Construction Project Management Info Exchange | Demonstrates improved liability control through immutable records of key exchanges using blockchain. |
| (Xu et al., 2022) | Instantiation | Construction, Occupational Safety and Health, Privacy | Minimizes privacy risks while improving OSH management using blockchain. |
| (Gupta & Jha, | Instantiation | Construction | Improves trust, transparency, and security through automated contract |
| 2023) | | Megaprojects, Contract Management | execution and stakeholder role definition. |
| (Gomes et al., 2022) | Instantiation | Construction, Supply Chain | SaaS concept enhances transparency and efficiency in construction SCM. |
| (Lu et al., 2022) | Instantiation | Construction, Compliance, Pandemic Response | Enables authentic, traceable e-inspections during pandemics with blockchain support. |
| (Lu et al., 2023) | Instantiation | Construction, Trust Management | Improves stakeholder trust with blockchain-based deployment framework in construction. |
| (Costa et al., 2022) | Instantiation | Construction, Waste Management | Improves CDW traceability and control with blockchain-based SaaS platform. |
| (Ahmadisheykhsarmast et al., 2023) | Instantiation | Construction Safety, Data Security, Transparency | Presents a blockchain-based system for authentic and tamper-proof accident data management using smart contracts and IPFS. |
| (Saygili et al., 2022) | Instantiation | Construction, Dispute Resolution, Contract, Transparency | Tests blockchain for construction disputes; increases resolution transparency and reduces effort, time, and cost. |

Table A5: Design Science BT research studies in local government domain

| Authors | Artifact Types | Features | Key Findings |
|---|---|---|---|
| (Alotaibi et al., 2025) | Model | Transparency, Public Records, Government | The GovBlockchain conceptual model is proposed to significantly enhance transparency in government records, as illustrated using the procurement cycle. |
| (Hue et al., 2025) | Model | Enterprise Architecture, DAOs, Governance | Proposes a reference architecture aligning sociopolitical governance values with DAO implementations via TOGAF and ArchiMate. |
| (Anastasiadou et al., 2021) | Model | E-Government, Governance, IS | Pairs governance challenges with IS solutions for transparency, participation, and public trust. |
| (Engelenburg et al., 2019) | Model | Public Safety and Security, Business-to-Government (B2G) Information Sharing, Data Reliability, Access Control | Develops architecture combining blockchain, business rules, and events to enable controlled, reliable data sharing between businesses and government. |
| (Van Haaren-van Duijn et al., 2024) | Method | Organizational Management, Blockchain Ecosystems, Governance | Introduced and validated the GOBLET guideline to help enterprises establish tailored governance across blockchain ecosystems. |
| (Akello et al., 2023) | Method | Public Safety, Law Enforcement, Gun Violence | Proposes efficient gun crime data management system to support tracing and crime prevention. |
| (Kenetey & Popesko, 2025) | Instantiation | Local Government, Budgetary Control | The designed consortium blockchain monitoring and evaluation system is expected to positively impact budgetary control and accountability in Ghanaian local government. |
| (Ghazinoory et al., 2024) | Instantiation | Public Policy, E-governance, Democratic Decision Making | A three-stage smart contract-based e-cognocracy model on Ethereum uses futarchy to overcome fraud and centralization in e-democracy. |
| (Shahaab et al., 2023) | Instantiation | Public Services, Companies Registration, GovTech | Demonstrates operational efficiency improvements using blockchain in public services. |
| (Søgaard, 2021) | Instantiation | Tax, VAT, Governance | Blockchain VAT platform reduces admin load and improves tax revenue flow and welfare. |
| (Abbas et al., | Instantiation | Railway, Maintenance, | Hyperledger-based archive increases stakeholder trust in train maintenance |
| 2020) | | Trust | records. |
| (Bettini De Miranda et al., 2025) | | Inter-organizational Collaboration, Governance | A conceptual framework is designed and evaluated, outlining blockchain governance mechanisms and smart contract usage to facilitate inter-organizational collaboration. |
| (Rossi et al., 2019) | | Information Systems, Governance | Outlines a future research agenda emphasizing empirical and socio-material blockchain studies. |

Table A6: Design Science BT research studies in software engineering domain

| Authors | Artifact Types | Features | Key Findings |
|---|---|---|---|
| (Pytel, 2023) | Construct | Product Traceability, Enterprise, Regulated Industries | BFEO ontology systematizes traceability terms for standardization across enterprise networks. |
| (Florez, 2022) | Model | Blockchain Governance, Software Engineering | Proposes new governance models and architecture to overcome blockchain system design challenges. |
| (Anwar et al., 2023) | Model | Privacy, Cybersecurity, IoT, AI, Blockchain | ML-driven framework identifies side-channel privacy threats; demonstrated using keystroke timing classification. |
| (Hülsemann & Tumasjan, 2019) | Model | Token Design, Crypto economics, Prediction Markets | ABM reveals network tokens incentivize long-term engagement more than investment tokens or cryptocurrencies. |
| (Pelt et al., 2021) | Model | Blockchain Governance, System Analysis, Comparison | Introduces a governance framework with six dimensions and three layers, validated via expert interviews and case studies. |
| (Al Ghanmi & | Model | Smart Contracts, | Introduces ExplanaSC framework for explainable smart contract design using |
| Bahsoon, 2024) | | Explainability, Human-Centered Design, GDTA | SA and GDTA to enhance transparency and usability. |
| (Sillaber et al., 2021) | Method | Software Engineering, Blockchain Development | The proposed integrated process model for engineering DLT-based smart contracts accounts for the specificities of decentralized ledger technology, helping software engineers streamline the development process and serving as a generic framework for DLT application development. |
| (Feulner et al., 2022) | Method | Event Ticketing, Digital Identity | Proposes an SSI-based framework for privacy-oriented ticketing with efficient verification and market control. |
| (Labazova, 2019) | Method | Blockchain Adoption, Strategy | Assesses blockchain projects for innovation and alignment, avoiding hype-driven adoption. |
| (Treiblmaier, 2019) | Method | Blockchain Research, Case Studies | Framework and checklist enhance rigor in blockchain case studies bridging industry and academia. |
| (Hoiss et al., 2021) | Method | IT Management, Permissioned Blockchain | Seven-category model helps manage blockchain operation complexities. |
| (Schubert et al., 2021) | Method | Blockchain, Token Design | Guides token use case development with decision support and validation. |
| (Koens & Poll, 2021) | Method | Blockchain Use Case Evaluation, Requirements Engineering | Identifies common issues and provides red flags and requirement templates for evaluating blockchain utility. |
| (Bouraga, 2025) | Method | Dapps, Conceptual Design, Blockchain Project Management | Proposes CASCADE, a framework aiding non-technical users in early-stage DApp planning to improve project success. |
| (Weiss & Obermeier, | Instantiation | Online Surveys, Trust, Data Privacy | Decentralized survey tool ensures immutable results and fair, private participation through blockchain. |
| 2021) | | | |
| (Weingaertner et al., 2018) | Instantiation | Smart Contract Creation, Legal Contracts, Non-IT Users, Blockly, Programming Accessibility | Demonstrates using Blockly for smart contract creation, allowing non-experts to generate Solidity contracts from legal documents with modularization support. |

Table A7: Design Science BT research studies in cybersecurity domain

| Authors | Artifact Types | Features | Key Findings |
|---|---|---|---|
| (Liang & Xu, 2025) | Construct | Cloud Computing, Cybersecurity, Digital Transformation | This review paper provides a research framework for analyzing cybersecurity challenges and opportunities in organizational digital transformation within cloud environments. |
| (Padalkar & Ghura, 2023) | Construct | Decentralized Finance (DeFi), Cybersecurity | The study highlights the need for greater scrutiny and improved security measures in DeFi projects, with predictive analytics identifying significant factors like funds lost, cryptocurrency chain, and funds returned as predictors of attack patterns. |
| (Al-Khasawneh & Mahmoud, 2025) | Model | Blockchain Systems, Cybersecurity, Big Data | A framework with seven key components is developed to enhance the security of blockchain-driven systems handling large amounts of data. |
| (Alzahrani et al., 2024) | Model | Digital Evidence, Database Forensics, Cybersecurity | A novel conceptual framework is proposed for forensic analysis of data from database systems using blockchain technology to more efficiently gather and analyze database incident data. |
| (Alotaibe, 2025) | Model | Cybersecurity, IoT Cybercrimes, Digital Forensics | The Blockchain-Based Forensic Investigation Metamodel (BBFIM) is developed to improve the productivity and accuracy of IoT cybercrime investigations by providing a secure, decentralized environment for storing and analyzing digital evidence. |
| (Liang et al., 2023) | Model | CPS, Cybersecurity, Resilience | Uses customized PoS to secure decentralized CPS against false data injection. |
| (Andrade-Salinas et al., 2020) | Model | IoT, Hyperledger, Cybersecurity | Feasibility model enables IoT devices to act as endorsing peers with improved security. |
| (Lockl et al., 2020) | Method | IoT, Cybersecurity, Trust | Improves IoT data reliability via blockchain logging and principles like modularity and parsimony. |
| (Alsaiary & Ahmed, 2024) | Instantiation | Mobile Applications, Cybersecurity | A system architecture and prototype are developed, successfully integrating malware detection with blockchain technology to enhance security in Android mobile applications. |
| (Mwansa & Kabaso, 2024) | Instantiation | Cybersecurity, Governance (Africa), Elections, Voting Systems | The BBVV system based on Algorand shows blockchain can deliver secure, transparent vote counting, though full consensus challenges persist. |
| (Weber & Buchkremer, 2022) | Instantiation | Cloud Computing, Compliance Management, Cybersecurity | Enables automated, notarized compliance attestation via blockchain; supports secure provider-organization communication. |
| (Awuson-David et al., 2021) | Instantiation | Cloud, Forensics, Cybersecurity, GDPR | BCFL framework ensures integrity, authenticity, and non-repudiation of log evidence in cloud environments. |
| (Sedlmeir et al., 2022) | Design Theory | Digital Identity, SSI, Internet Security | Defines nine core SSI principles and conceptualizes identity regime transitions. |

Table A8: Design Science BT research studies in intellectual property management domain

| **Authors** | **Artifact Types** | **Features** | **Key Findings** |
|---|---|---|---|
| (Gong et al., 2021) | Model | Crowdsourcing, Knowledge Management | Design integrates blockchain and smart contracts to reduce distrust and improve knowledge sharing. |
| (Hoffmann, 2021) | Model | Behavioral Research, Data Integrity | Combines blockchain and AI to prevent data forgery, pair scholars with audiences, and provide immutable data snapshots. |
| (Ciriello et al., 2023) | Method | Music Industry, Digital Rights Management (DRM) | The proposed design principles offer an integrated and flexible solution for blockchain-based digital rights management systems, enhancing intellectual property protection in the music industry. |
| (Knott et al., 2022) | Method | Blockchain Apps, User Engagement, Creative Industries | Develops a blockchain app using persuasive design and provides seven user engagement recommendations. |
| (Sheldon, 2022) | Method | Asset Ownership, Provenance, Risk Management, NFTs | Proposes risk and control framework to evaluate blockchain’s reliability in tracking physical asset ownership. |
| (Lu & Wu, 2024) | Instantiation | Collaborative Digital Environments, Building Design, Intellectual Property | A prototype system demonstrates a blockchain-based deployment framework for effectively protecting building design intellectual property rights in collaborative digital environments. |
| (Carvalho, 2021) | | Video Gaming Industry, Consumer Protection | Smart contracts address transparency issues in loot boxes; demonstrated via a DApp. |
| (Carvalho et al., 2023) | | Sports, Collegiate Athletics, Inclusion, NFTs | NFT-based royalties promote financial inclusion and transparency for student-athletes. |
| (Notheisen et al., 2017) | | Asset Trading, Trust-Free Systems, Transaction Risk | Proposes POC for trading real-world assets (e.g. cars) using blockchain to mitigate risk and support tamper-free registries. |
| (Wu et al., 2023) | | CWM, Circular Economy, | Proposes and simulates an NFT-enabled passport system for CWM to improve |
| | | NFTs, Cross-Border Trading | trading efficiency, transparency, and prevent duplicate issuance. |
| (Naderi & Shojaei, 2024) | | AEC, NFTs, Digital Twins, Circular Economy | Uses NFTs to securely manage Digital Twin ownership and promote traceability, trust, and sustainability. |

Table A9: Design Science BT research studies in smart cities, energy, water, waste management domains

| Authors | Artifact Types | Features | Key Findings |
|---|---|---|---|
| (Albugmi, 2025) | Model | Smart Cities, IoT Security | The proposed Hybrid Detection and Prevention IoT Framework (HDPIoTF) leverages blockchain technology to enhance security in smart city environments. |
| (Choudhuri et al., 2023) | Model | Urban Digitization, Smart Cities, Governance (India) | Enterprise architecture enables secure and multi-functional urban digitization to foster circular cities. |
| (Rimsan & Mahmood, 2020) | Model | Energy, Transparency, Smart Contracts | Tracks energy data securely with Ethereum and legacy system integration. |
| (Anthony, 2024) | Model | LECs, Energy Prosumption, AioT, Smart Grid, DLT | Develops a decentralized AIoT model enabling secure, real-time energy trading and presumption in citizen-centered communities. |
| (Gholizadeh, 2025) | Method | Logistics (European Union), Energy Sector, Payments | A blockchain-based method is proposed to provide secure, reliable, and transparent energy logistics and payments within the European Union. |
| (Bai et al., 2024) | Method | Project Management, Smart Cities, Building Information Modeling | A blockchain-based responsibility management and collaboration framework, validated through a constructed blockchain network, effectively addresses the needs of Smart City BIM projects. |
| | | (BIM) | |
| (Schmid et al., 2024) | Method | Hydrogen, Certification, Energy Market (EU) | A blockchain-based certification system (BLC-CS) is designed for the EU hydrogen market, aiming to streamline and secure the certification process for green hydrogen. |
| (Buyssens & Viaene, 2024) | Method | Resource Trade Water Management Sustainability | Design principles for a blockchain-based multi-sided platform for the sustainable trade and smart distribution of water are proposed, leveraging affordance theory to address water scarcity challenges. |
| (Hoess et al., 2022) | Method | EV, eRoaming, SSI | Combines blockchain with SSI for compliant, decentralized EV eRoaming. |
| (Razo-Zapata et al., 2017) | Method | Smart Grids, Energy, IT Architecture | Provides a holistic valuation for Smart Grid IT projects, beyond cost, focusing on efficiency and emissions. |
| (Hasan et al., 2025) | Method | EV Batteries, Digital Passports, Sustainability, NFTs, Carbon Tracking | Develops NFT-based digital passports for EV batteries to enable traceability, sustainability metrics, and regulatory compliance using blockchain. |
| (Yessenbayev et al., 2024) | Instantiation | IoT, Nuclear Waste Management, Public Safety | A prototype system combining IoT and blockchain technology is implemented to provide safe, transparent, and immutable real-time monitoring of nuclear waste along its complete lifecycle across stakeholders. |
| (Utz et al., 2023) | Instantiation | CRM, Energy Sector, Loyalty Programs | Restores trust via transparency and usability; tested in green electricity tariffs. |
| (Jefferson Macedo et al., 2023) | Instantiation | Dam Management, Public Safety, Interoperability | Enhances dam registration and inspection via immutable, transparent data recording. |
| (Hukkinen et al., 2019) | Instantiation | Ethereum, Electricity, Smart Contracts | Smart contract optimization reduces gas by 11%; guidelines improve efficiency though limitations persist. |
| (Johanning et al., 2020) | Instantiation | Energy Economics, P2P Markets, Experimental Research | LabChain enables experimentation on P2P electricity trade involving human actors to study behavioral patterns and market dynamics. |
| (Ângelo & Barata, 2022) | Design Theory | Heavy Industries, Public Health, Water Management | Models digital twins and architecture for outbreak detection and cooling tower safety. |

Table A10: Design Science BT research studies in textile, agriculture, automotive, real estate, and manufacturing

Domains

| **Authors** | **Artifact Types** | **Features** | **Key Findings** |
|---|---|---|---|
| (Engelmann & Schwabe, 2021) | Construct | Used Car Markets, Privacy, Platform Design, Trust | Finds disclosure expectations for car data and recommends platform design to support transparency without relying on interpersonal trust. |
| (King et al., 2024) | Model | Food Safety, Supply Chain, Smart Farming, Agriculture | A new conceptual framework is introduced that merges blockchain technology with ontology-based data standardization to establish a transparent, reliable, and efficient crop traceability process from farm to table. |
| (Ballatore et al., 2024) | Model | Data Sharing, Automotive Industry, Digital Servitization | A Polkadot-based multichain architecture is designed, providing design principles for integrating blockchain technology into interorganizational data-sharing contexts within the connected vehicle ecosystem. |
| (Exter & Radosavljevic, 2023) | Model | Real Estate Transactions | Proposes a tokenization-based smart contract model to enhance speed, transparency, and symmetry in real estate. |
| (Cu et al., 2021) | Model | Fractional Ownership, DAOs, Real Estate | Mitigates zero-sum conflicts in real estate through trustful, equal DAO participation. |
| (Wouda & Opdenakker, 2019) | Model | Commercial Real Estate, Transaction Processes, Market Transparency, Data Management | Designs a blockchain application to consolidate physical and contractual data for improved transparency and transaction efficiency. |
| (Exter & Radosavljevic, 2023) | Model | Commercial Real Estate, Smart Contracts, Transaction Processes, Tokenization, Transparency | Proposes a smart contract design model for real estate transactions using blockchain tokenization, improving efficiency and transparency. |
| (Exter & Radosavljevic, 2024) | Model | Commercial Real Estate, Smart Contracts, Tokenization, Transparency | Conceptualizes smart contracts using Ethereum and tokenization to enhance efficiency and reduce transaction costs in real estate. |
| (Lin et al., 2024) | Method | Real Estate, SMEs, Financing, Transparency, Credibility | Proposes a blockchain framework and evaluation model improving credit transparency and traceability in SME real estate. |
| (Shao & Marwa, 2024) | Method | Agriculture, Food Security | Blockchain technology and smart contracts practically improve transparency, traceability, and integrity in the seed certification process, offering evidence-based frameworks for sustainable agricultural systems. |
| (Bauer et al., 2020) | Method | Blockchain Ecosystems, Automotive Industry, Strategy | Outlines blockchain value through product innovation, operational efficiency, and customer intimacy in decentralized ecosystems. |
| (Abreu et al., 2025) | Instantiation | Textile Industry, Product Traceability | A blockchain-based Digital Product Passport prototype, demonstrated in the textile industry, proves the feasibility of enhancing transparency and circularity by tracking products across their lifecycle. |
| (Shao et al., | Instantiation | Warehouse Receipt | An ensemble design of a blockchain-based digital Warehouse Receipt System |
| 2023) | | Systems (WRS), Financial Access, Agriculture, Cash Crops | (WRS) is advanced as a proof of concept to improve transparency and trust in the agricultural sector, particularly for smallholder farmers' access to credit |
| (Amend et al., 2024) | Instantiation | Cooperatives, Developing Countries, Agriculture, Smallholder Farmers | The AgriDAO, a cooperative-oriented Decentralized Autonomous Organization (DAO) governed by smart contracts and enabled by blockchain, is developed and evaluated to guide researchers and practitioners in solving problems related to smallholders and cooperatives. |
| (Liu & Zuo, 2025) | Instantiation | Car Rental, Sharing Economy | The proposed blockchain-based platform provides a trustworthy, reliable, and transparent environment for the car rental ecosystem, addressing information injustice. |
| (Koustas et al., 2023) | Instantiation | Manufacturing, Industry 4.0, IIoT | Utilizes ERC-721 tokens and RFID sensors on a private Ethereum blockchain to track production processes with data integrity. |
| (Saba et al., 2023) | Instantiation | Agriculture, Banking, Financial Inclusion | Block Records app helps farmers secure and share transactions to access agricultural credit. |
| (Cu et al., 2023) | Instantiation | Real Estate, Governance, Compliance | Implements a DAO system for fractional real estate ownership with built-in GRC. |
| (Zavolokina et al., 2021) | Instantiation | Used Car Market, Information Asymmetries, Trust, Reputation Mechanisms, Data Analysis | Develops a blockchain platform prototype for used car sales; enhances trust via reputation systems and analytics if information quality is maintained. |
| (Engelmann & Schwabe, 2024) | Instantiation | Used Cars, Certified Data, Customer Journey | Creates a chat system for selective blockchain data exchange in negotiations; improves information trust. |
| (Mogos & Fragapane, | Design Theory | Textile and Clothing, Value Chains, | Develops roadmaps for digital Circular Manufacturing and Social-LCA in TC value chains using blockchain for transparency. |
| 2022) | | Sustainability | |

Table A11: Design Science BT research studies in organizational management

Domain

| Authors | Artifact Types | Features | Key Findings |
|---|---|---|---|
| (Zavolokina et al., 2023) | Construct | Information Systems, Blockchain Design | The study suggests a set of design elements that can be implemented to foster an end-user's trust in blockchain platforms, helping designers build more trustworthy systems. |
| (Lebioda et al., 2019) | Model | CPPS, Industry 4.0 | Increase trust in multi-agent systems using GAIA-based blockchain integration. |
| (Herrgos et al., 2020) | Model | Semiconductor, Operations Management | Evaluates blockchain’s use for planning in high-automation semiconductor production. |
| (Weking et al., 2020) | Model | Blockchain, Business Models, Innovation | Five archetypes derived from 99 ventures to guide blockchain-driven innovation. |
| (Ballandies et al., 2024) | Method | Customer Feedback Systems, Organizational Management | Design principles for blockchain-empowered customer feedback systems (CFS) are established, demonstrating how the integration of Design Science Research with value-sensitive design methods can lead to more efficient and value-aligned software artifact development. |
| (Emami et al., 2025) | Method | Order Allocation, Business Models, SCM, Supplier Selection | Demonstrated feasibility of smart contract-based SSOA systems on Ethereum, solving centralization and effectiveness issues. |
| (Bezuidenhout & Nel, 2023) | Method | Cryptocurrency, Blockchain Technology | The proposed nonlinear proof-of-work (nlPoW) algorithms effectively curtail hash computations in Bitcoin mining, achieving energy efficiency |
| | | | enhancements without compromising decentralization. |
| (Kölbel et al., 2023) | Method | Additive Manufacturing, Marketplaces | Synthesizes requirements and principles for implementing blockchain-enabled matchmaking-marketplaces. |
| (Mcloughlin et al., 2022) | Method | Industry 4.0, Business Model, Predictive Maintenance | SL-BMD method supports designing service logic-embedded business models for predictive maintenance. |
| (Hofmann, 2020) | Method | Scalability, System Architecture | Four-step process aids tech selection for scalable blockchain systems. |
| (Große et al., 2024) | Instantiation | Trust Management, Inter-organizational Collaboration, Capacity Exchange | Six design principles for establishing trust in inter-organizational capacity exchange are instantiated into a blockchain-based artifact, demonstrating their effectiveness in mitigating behavioral uncertainties in peer-to-peer networks. |
| (Asprion et al., 2023) | Instantiation | Organizational Ethics, Trust | Build digital trust through immutable reporting for whistleblowers using blockchain. |
| (Marella & Vijayan, 2020) | Instantiation | Instantiation HR, Recruitment, Verification | Hash-based CV verification prototype reduces fraud and builds trust in hiring. |
| (Mattila et al., 2021) | Instantiation | Product Lifecycle, Cross-Industry | Blockchain ensures accurate single product states and incentives across industries. |
| (Fridgen et al., 2018) | Instantiation | Business Process Management, Workflow Automation, Financial Services, Auditability | Implements a blockchain prototype for cross-organizational workflow management improving auditability and automation in documentary letter of credit processes. |
| (Behrouzi et al., 2023) | Instantiation | Loyalty Programs, Marketing, Customer | Implements a decentralized loyalty program enhancing interoperability, transparency, and customer value. |
| | | Engagement, Smart Contracts | |
| (Ballatore et al., 2024) | Instantiation | Customer Engagement, CFS, Value-Sensitive Design | Implements blockchain-based CFS and proposes design principles enabling context-driven feedback and value alignment. |
| (Brender et al., 2024) | Instantiation | Risk Management, Internal Control Systems, Corporate Governance, Audit Practice, Transparency | Proposes a blockchain control framework to modernize audit practices, promote stakeholder collaboration, and enhance transparency. |
| (Witt et al., 2025) | Instantiation | E-Business, E-Negotiations, NSS, Web3 | Extends Negoisst with blockchain, assessing its technical feasibility and decentralized negotiation use cases. |

Table A12: Design Science BT research studies in data privacy domain

| Authors | Artifact Types | Features | Key Findings |
|---|---|---|---|
| (Ongena et al., 2018) | Construct | Waste, Smart Contracts, Fraud Prevention | Shows preparedness key to applying blockchain to pollution and fraud in waste systems. |
| (Burmaoglu et al., 2020) | Model | STI Policy, Decentralization | Enables inclusive policy development by linking idea creation to impact. |
| (Konashevych, 2020) | Model | Public Registries, Interoperability, Distributed Ledger Technology (DLT), Database Protocols | Proposes a conceptual cross-blockchain protocol for public registries, promoting blockchain agnosticism and peer-to-peer transaction capabilities. |
| (Ostern & Riedel, 2021) | Model | KYC, ICOs, AML, Compliance, Identity Fraud | Designs blockchain-based compliant-by-design KYC blueprint for ICOs to lower fraud and regulatory costs. |
| (Brötzmann & Rüppel, 2025) | Model | AEC, Digital Twins, Data Security, Immutability, Traceability | Examines blockchain-based digital twins in AEC, derives insights, and proposes a blockchain concept to enhance data security and asset lifespan. |
| (Lin et al., 2025) | Model | Internal Control Systems, Fraud Prevention, Real-time Tracking | Proposes integration of blockchain, smart contracts, IoT, and oracles for real-time fraud prevention and performance tracking. |
| (Adilieme et al., 2024) | Model | Property Valuation, Fraud Prevention, Transparency | Develops and tests Propchain to reduce bias in valuations using blockchain for transparency despite contextual challenges. |
| (Zavolokina et al., 2019) | Method | Trust, Blockchain UX, Digital Dossiers | Set of design elements boost trust in blockchain platforms beyond technical claims. |
| (Sharma et al., 2019) | Method | PHC, EMR, Genomics, Trust | Design enhances transparency and traceability for trust-less PHC platforms. |
| (Hofmeier et al., 2024) | Method | Digital Identity, PKI, Electronic Signatures, Data Sovereignty | Presents a secure, scalable identity protocol for decentralized data control and digital signature management. |
| (Hoess et al., 2025) | Method | MaaS, Digital Wallets, Identity | Proposes a hybrid digital wallet system for seamless mobility across providers and systems. |
| (Farshid et al., 2019) | Instantiation | Blockchain, GDPR, Data Privacy | Prototype balances blockchain integrity with data deletion for GDPR compliance. |
| (Notheisen et al., 2017) | Instantiation | Asset Trading Trust-Free Systems | Blockchain reduces risk and improves transparency in asset sales like used cars. |
| (Chanson et al., 2019) | Instantiation | IoT Privacy Security | CertifiCar ensures tamper-resistant, scalable sensor data exchange. |
| (Regner et al., 2019) | Instantiation | NFT, Ticketing, Fraud Control | NFTs prevent fraud, control resale, and provide managerial insights. |
| (Carvalho, 2020) | Instantiation | Prediction Markets, LMSR Permissioned Blockchains, Data Availability, Security, Privacy | Implements LMSR on a permissioned blockchain to overcome availability, security, and privacy issues in centralized models. |
| (Precht & Marx Gómez, 2022) | Instantiation | International Trade, Bills of Lading, Electronic Documentation, Private Blockchain, Privacy | Implements a private blockchain for electronic Bills of Lading, improving privacy and feasibility despite system complexity. |
| (Martins Gonçalves et al., 2023) | Instantiation | GDPR, Data Privacy, Surveys, IPFS | Implements GDPR-compliant system combining Hyperledger Fabric and IPFS for secure survey data handling with right to erasure. |
| (Stockburger et al., 2021) | Instantiation | Shows how blockchain can unify travel credentials across networks, boosting privacy and user control. | Public Transport, Identity, SSI, Privacy |
| | | | |

Table A13: Design Science BT research studies in big data domain

| **Authors** | **Artifact Types** | **Features** | **Key Findings** |
|---|---|---|---|
| (Alshammari, 2024) | Model | Big Data, Data Security | A secure big data model, consisting of three main processes and based on blockchain technology, is developed to ensure data integrity and security. |
| (Bauer-Hänsel et al., 2024) | Model | Economics, Welfare Optimization, Data Markets, Data Trading | A market model for a blockchain-based data trading marketplace is proposed, demonstrating that a logarithmic pricing function can maximize data trading and welfare, while warning of a tipping point in transaction fees. |
| (Aparecido Petroni et al., 2020) | Model | Digital Chain of Custody, Smart Contracts, Data Storage, Forensics | Proposes architecture using smart contracts and blockchain for maintaining digital chain of custody (based on abstract only). |
| (Heideman et al., 2024) | Method | Smart Contracts, Data Markets, Data Quality | A smart contract-based framework is developed and implemented to enable peer-to-peer value exchange in data markets while automatically enforcing consensus between data sellers and buyers on data quality. |
| (Prat, 2021) | Method | Emerging Tech, Text Mining, Big Data | Uses news-based text mining to guide research in evolving technologies like blockchain. |
| (Driessen, 2021) | Method | Blockchain, Staking, Cloud Services | Presents a vision and roadmap for managing staking assets with blockchain, addressing stakeholder challenges. |
| (Van Den Heuvel et al., 2021) | Method | DLT, Data Sharing, Trust | Maps DLT traits to trust types using AHP, aiding DLT selection in networks. |
| (Alsulbi et al., 2021) | Instantiation | Big Data, Data Storage, Cloud Security | Uses blockchain and mobile agents for secure and private Big Data storage. |
| (Keller & Kessler, 2018) | Instantiation | Data Provenance, Traceability, Blockchain Feasibility | Implements a blockchain prototype for data provenance (Label Chain), demonstrating functionality while evaluating technological readiness. |
| (Heideman et | Instantiation | Data Markets, Data | Implements Ethereum-based framework enabling P2P value exchange while |
| al., 2024) | | Quality, Smart Contracts | enforcing quality consensus on data. |
| (Weber & Buchkremer, 2022) | Instantiation | Cloud, Compliance, Transparency, IDS | Supports compliance via secure, blockchain-verified configurations and documentation for cloud security systems. |

Table A14: Design Science BT research studies in education, project management, environmental sustainability Domains

| Authors | Artifact Types | Features | Key Findings |
|---|---|---|---|
| (Abdullah et al., 2024) | Model | Education, Data Privacy | A solution model is proposed to enhance the privacy and security of student learning data, fostering trust and promoting blockchain adoption in education. |
| (Anthony Jnr, 2024) | Model | Collaborative Enterprise, Distributed Ledger Technologies (DLT) | A standardized architecture is presented to support DLT interoperability and intraoperability within collaborative enterprise environments, addressing challenges in blockchain integration. |
| (Du et al., 2025) | Model | Information Management, PPP Projects, Project Supervision | Framework improves data integrity in PPP oversight by anchoring supervision info to original records via a blockchain-based system. |
| (Tišma & Škrtić, 2023) | Model | Environmental Economics, LCSA | Supports verifiable records for agile sustainability decisions with integrated blockchain model. |
| (O’Leary et al., 2017) | Model | Org Behavior, Project Management | Concept enables IP attribution and visibility in group projects via immutable blockchain records. |
| (Janze, 2017) | Model | Academic Publishing, Crypto, Decentralization | Proposes APOLLO peer review system with crypto incentives to reduce bias. |
| (Bahnas et al., 2024) | Method | Engineering Projects, Project Management | A framework is introduced for implementing blockchain-based Critical Chain Project Management (CCPM) buffer monitoring to enhance control in engineering projects. |
| (Fahmideh et al., 2024) | Method | Blockchain System Development | A comprehensive framework is developed to guide practitioners in designing and comparing Information Systems Development Methodologies (ISDMs) tailored for blockchain system development. |
| (Amaral De Sousa et al., 2024) | Method | Smart Contracts, Business Process Management, Model-Driven Engineering | The B-MERODE language is designed and demonstrated as an improved artifact-centric and blockchain-enabled business process modeling language that supports formal verification and automatic smart contract generation. |
| (Li et al., 2023) | Method | EV Industry, Waste Management, Recycling, Environmental Policy | Blockchain tokens combat poor recycling practices, boosting social benefits despite higher costs. |
| (Peruccon et al., 2023) | Method | Education, Sustainability, DLTs | Visual tools foster shared understanding in DLT education across disciplines. |
| (Keller et al., 2024) | Instantiation | Blockchain (Proof-of-Work), Education, Virtual Reality (VR) | A VR module teaching PoW with Bitcoin increased learning effectiveness through immersive experience, proving VR's value in explaining complex tech concepts. |
| (Scott et al., 2023) | Instantiation | Waste Management, Environmental Sustainability | Hybrid blockchain tracks waste, incentivizes participation, and improves transparency via gamification. |
| (Al Shehhi & Almarri, 2022) | Instantiation | Higher Education, E-learning, LMS | Boosts LMS performance and personalization via gamification and blockchain integration. |
| (Beck et al., 2023) | Instantiation | Environment, $CO2$ Monitoring, International | Monitors and reduces automotive $CO2$ emissions through cross-national ledger cooperation. |
| | | Cooperation | |
| (Kiiskilä et al., 2023) | Instantiation | Education, SSI, Digital Credentials | Uses EBSI blockchain to verify educational credentials across borders. |
| (Guerreiro et al., 2020) | Instantiation | Food, Car Registration, BPM | Reports lessons from blockchain for decentralized process control, evaluating DEMO and BPMN modeling methods. |
| (Fridgen et al., 2018) | Instantiation | BPM, Workflow, Audit | Prototype improves documentary letter of credit processing with blockchain auditability. |
| (Ritchi et al., 2022) | Instantiation | Business Process Management, Expenditure Cycle, Procure-to-Pay, Information Integrity, Access Control | Instantiates a Hyperledger Fabric-based permissioned blockchain with Attribute-based Access Control for procure-to-pay process, improving data integrity, visibility, and confidentiality. |
| (Kishore et al., 2021) | Instantiation | Education, Micro-credentials, Digital Certificates, Administrative Efficiency, User Adoption | Develops a blockchain-based micro-credential system that improves administrative efficiency, with adoption challenges tied to blockchain knowledge. |
| (Oyelere et al., 2020) | Instantiation | Education, Smart Learning Environments, Digital Storytelling, Learning Analytics, Accessibility | Implements a learning ecosystem integrating storytelling, blockchain, and analytics to support inclusive and adaptive pedagogy. |
| (França et al., 2020) | Instantiation | Solid Waste Management, Municipal Services, Social Currency, Environmental Education, Inclusion | Describes Ethereum-based waste management improving education, health, and inclusion through social crypto-coins. |

Table A15: Design Science BT research studies in miscellaneous domain

| Authors | Artifact Types | Features | Key Findings |
| --- | --- | --- | --- |
| (Hoess et al., 2025) | Model | Mobility-as-a-Service (MaaS), Transportation | A novel IS architecture and design principles are proposed to enable seamless multimodal mobility through digital wallets, bridging centralized and decentralized solutions. |
| (Mogos et al., 2024) | Model | Value Chain Sustainability, Social-Life Cycle Assessment (S-LCA) | A conceptual model for a blockchain-enabled Social-Life Cycle Assessment service is proposed to increase value chain sustainability. |
| (González-Mendes & Costa, 2025) | Model | Tourism Companies, Business Models | A new Business Model Canvas is generated using a design science approach to help organizations, specifically tourism companies, strategically implement blockchain and transform their business models. |
| (Siemon et al., 2020) | Model | Emergency Response, Coordination | Demonstrates blockchain’s potential to provide secure communication during crises. |
| (Diniz et al., 2021) | Model | Sustainability, GHG Tracking | Improves GHG Scope 2 verification with blockchain-based product tracking. |
| (Trček, 2022) | Model | Cultural Heritage, Digitization, Tourism | Creates a blockchain framework to preserve heritage and link to tourism via mobile apps and incentives. |
| (Kapsammer et al., 2020) | Model | Volunteer Management, Life-long Learning, NPOs, Trust, Semantic Web, Linked Data | Introduces a blockchain-based volunteer engagement ecosystem with ontology and web app using semantic web for engagement asset digitalization and exploitation. |
| (Santos et al., 2024) | Model | Evidence Management, ICCs, Tamper-proof | Ensures multi-level trust and immutable chain of custody for evidence management using blockchain, improving judicial authenticity and |
| | | Records, Judicial Proceedings | verification. |
| (Bokolo, 2022) | Model | DLT, Interoperability, Virtual Enterprises, IOTA, MaaS | Proposes an IOTA-based layered model for interoperable virtual asset payments in electric mobility as a service. |
| (Du et al., 2025) | Method | Environmental Sustainability, Electronic Waste Management, Recycling | A blockchain-based framework is proposed to optimize cell phone recycling through improved transparency, stakeholder collaboration, and innovative NFT incentives for consumer participation. |
| (Barata et al., 2020) | Method | PLM, Digital Twins, Sustainability | PBIS captures complex product lifecycles using blockchain and digital twins. |
| (Subramanian et al., 2024) | Method | Crypto Price Prediction, DSS, LSTM, social media, News | Builds an LSTM-powered DSS using social and news signals to forecast Bitcoin prices and construct outperforming portfolios. |
| (Jenkins et al., 2025) | Instantiation | Emissions Tracking, Sustainability, Environmental Management | A prototype technological solution is proposed that leverages blockchain, NFTs, and smart contracts to effectively track and report greenhouse gas emissions. |
| (Cerchione, 2025) | Instantiation | Sustainability, Supply Chains, Circular Economy, Customer Engagement | Developed and tested a blockchain platform demonstrating how decentralization boosts customer engagement in circular processes. |
| (Yamaguchi et al., 2021) | Instantiation | RECs, Sustainability, Org. Behavior | Finds org. position impacts blockchain adoption and stakeholder artifact interpretation for RECs. |
| (Morisse et al., | Instantiation | Bitcoin, Entrepreneurship, | Tool links Bitcoin community activity with social signals to aid entrepreneurial |
| 2018) | | social media | awareness. |
| (Wickboldt & Kliewer, 2019) | Instantiation | Aviation, Certificates, MRO | Digitizes workshop docs using Hyperledger, ensuring tamper-proof certification. |
| (Udokwu, 2024) | Design Theory | Research Collaboration, Game Theory | Developed token distribution and dynamic token utility models, along with their simulations, demonstrate the economic feasibility of blockchain-based research collaboration platforms. |